\documentclass[conference,10pt]{IEEEtran}
 
\usepackage{algorithm}
\usepackage{algorithmic}
\usepackage{amsmath}
\usepackage{amssymb}
\usepackage{subcaption}
\usepackage{xcolor}
\usepackage{float}
\usepackage{tcolorbox}
\usepackage{wrapfig}
\usepackage{titlesec}
\titlespacing{\section}{0pt}{6pt}{4pt}
\titlespacing{\subsection}{0pt}{5pt}{3pt}
\usepackage{tabularx}
\usepackage{booktabs}
\usepackage{pifont}
\usepackage{tikz}
\usepackage[table]{xcolor}
\usepackage{makecell}
\usepackage{enumitem}
\usepackage{graphicx}
\usepackage{cite}
\usepackage{url}

\definecolor{headerblue}{HTML}{005b96}
\definecolor{prismablue}{HTML}{E8F1FA}
\definecolor{inacuratered}{HTML}{D32F2F}
\definecolor{accurategreen}{HTML}{2E7D32}
\definecolor{tableborder}{HTML}{B0B0B0}
\definecolor{prismablue}{HTML}{EFF6FC}
\definecolor{tableborder}{HTML}{4A5A6A}
\definecolor{inacuratered}{HTML}{B0201B}
\definecolor{accurateblue}{HTML}{1F4E99}

\newcommand{\bstep}[1]{%
  \mbox{\tikz[baseline=(char.base)]{%
    \node[shape=circle, fill=black, minimum size=1.01em, inner sep=0pt] (char)
      {\color{white}\scriptsize\bfseries #1};%
  }}%
}

\newcolumntype{M}{>{\centering\arraybackslash}p{2.2cm}}
 
\begin{document}
 
\title{PRISMA: Multivariate Anomaly Detection and Root-Cause Diagnosis for Open RAN}

\author{
\IEEEauthorblockN{Ioannis Panitsas\textsuperscript{*},
Pranshav Gajjar\textsuperscript{\textdagger},
Emmanuel Ojo\textsuperscript{\textdagger},
Vijay K.~Shah\textsuperscript{\textdagger},
Leandros Tassiulas\textsuperscript{*}}
\IEEEauthorblockA{\textsuperscript{*}Department of Electrical and Computer Engineering, Yale University, New Haven, CT, USA}
\IEEEauthorblockA{\textsuperscript{\textdagger}Department of Electrical and Computer Engineering, North Carolina State University, Raleigh, NC, USA}
}

\maketitle
 
\begin{abstract}
The transition to Open Radio Access Network (\mbox{O-RAN}) architectures introduces flexibility and programmability but also increases system complexity, making network diagnosis increasingly challenging. Accurate anomaly detection alone is not a complete solution: operators must know which network metrics are affected, when the anomaly unfolded, and what likely caused it, aspects that existing methods largely neglect. To address these challenges, we present \texttt{PRISMA}, a unified framework that bridges real-time anomaly detection with explainable diagnosis in O-RAN. \texttt{PRISMA} overcomes these limitations through three components. First, it employs a lightweight time-series encoder at the edge to learn accurate temporal representations for efficient anomaly detection. Second, it introduces telemetry-pruning mechanisms that localize anomalies across spatial and temporal dimensions by identifying responsible network metrics and abnormal intervals. Third, it uses this attributed telemetry as structured context to ground an off-the-shelf, cloud-hosted Large Language Model (LLM), guiding it to generate numerically faithful, evidence-grounded root-cause reports without domain-specific fine-tuning. We implement \texttt{PRISMA} in a real O-RAN testbed and evaluate it using public datasets and real anomalies. The results demonstrate that \texttt{PRISMA} achieves state-of-the-art detection performance ($0.98$ F1), transfers effectively to unseen wireless environments ($\geq 0.92$ F1), produces grounded and actionable root-cause-analysis reports, and requires low computational resources.
\end{abstract}
\section{Introduction}

The Radio Access Network (RAN) is undergoing a fundamental transition from a proprietary system toward an open and disaggregated architecture known as Open RAN (O-RAN) \cite{open_ran_1}. However, while the openness of Open RAN introduces significant advantages, it also gives rise to new and largely unexplored operational challenges \cite{openran_challenges_4}. In particular, the disaggregation of the RAN creates complex interactions among the loosely coupled network functions, making system behavior increasingly difficult to monitor, understand, and diagnose.   

Real-world incidents highlight these difficulties. Failures in RAN deployments have rapidly escalated into large-scale outages and performance degradations \cite{meyer2024attoutageopenran, morris2024openran}, in several cases requiring days to restore and disrupting connectivity for millions of users. Post-incident analyses indicate that the primary challenge was not anomaly detection but root-cause identification: software faults \cite{OptusOutage}, misconfigurations \cite{spotlight}, and interoperability issues \cite{meyer2025openranopenness} appeared in telemetry yet could not be rapidly attributed to their causes. The key challenge is therefore not \textit{whether} a failure exists, but \textit{what} caused it, \textit{where} it originated, and \textit{when} it actually occurred.

Early rule-based detectors \cite{statistical_approaches_1} have given way to learning-based methods that learn patterns and correlations from telemetry \cite{ad_2}, but these exhibit several limitations. Many optimize detection accuracy alone, neglecting robustness and generalization to unseen deployments~\cite{ad_4,ad_5,ad_6, fedjam}, and most operate as black boxes offering little insight into an anomaly's cause \cite{ad_5}. Even when localization is attempted, explanations remain coarse: they rank feature importance without identifying the temporal segments over which the anomalous behavior unfolds \cite{explain2, explain4, explain5}, and are rarely expressed in clear, human-interpretable language. As a result, alerts are hard to translate into timely operational decisions, limiting their effectiveness and undermining operator trust \cite{ai_ran_challenges_1, ai_ran_challenges_2, ai_ran_challenges_3}.

Diagnosing such faults requires three properties at once: detection within the latency and resource constraints of the edge, evidence localizing the anomaly along both the affected Key Performance Indicators (KPIs) and time segments, and a natural-language explanation of the root cause grounded in the underlying telemetry. Foundation models are appealing candidates; however, as we show in Section~\ref{sec:motivation}, none satisfies all three: a Large Language Model (LLM) explains fluently but detects unreliably, exceeds real-time latency constraints, and hallucinates over raw telemetry, whereas a Time-Series Foundation Model (TSFM) detects accurately at lower computational cost while returning a single anomaly score that neither localizes nor explains the anomaly. These limitations are not deficiencies of any single model, but of the formulation: each model is asked to perform a task it was never designed for. What is needed instead is a decomposition in which detection, evidence localization, and explanation are each assigned to the component best suited to them, and connected such that no stage discards the evidence the next one depends on.

Building on this insight, we propose \texttt{PRISMA}, a system that treats anomaly detection and explainable diagnosis as a chain of information-preserving transformations carrying evidence from raw telemetry to natural-language explanation. Given a multivariate telemetry window, \texttt{PRISMA} detects anomalous behavior with a lightweight time-series encoder, estimates \emph{localized diagnostic evidence} by identifying the responsible telemetry and time segments, and grounds the generated explanation strictly in that attributed evidence. Because evidence selection is shifted upstream of the language model, \texttt{PRISMA} is backbone-agnostic, requires no domain-specific fine-tuning, and produces diagnoses that are numerically faithful rather than merely fluent. Detection runs continuously at the edge, while subsequent stages execute in the cloud only once an anomaly is flagged, decoupling diagnosis from the network's real-time control loop and ensuring that only attributed evidence, not raw telemetry, traverses the backhaul. More specifically, this work makes the following contributions:

\noindent $\bullet$ We empirically characterize why general-purpose foundation models fall short on O-RAN telemetry, quantifying the accuracy gap between language and time-series models, the cost and context limits that preclude LLM inference on raw telemetry, and the hallucinations that undermine diagnosis.

\noindent $\bullet$ We introduce \texttt{PRISMA}, a unified framework for anomaly detection and explainable root-cause analysis in Open RAN, built on the principle that diagnostic faithfulness is determined by what evidence reaches the language model rather than by which model receives it, reducing KPI deviation in generated diagnoses from $48.29\%$ to $0.48\%$.

\noindent $\bullet$ We design an attribution mechanism that combines channel-level perturbation along the spatial dimension with a merged attention and occlusion signal over temporal patches, jointly recovering the affected KPIs and the time interval over which the underlying anomaly unfolds.

\noindent $\bullet$ We integrate \texttt{PRISMA} in an experimental Open RAN testbed and evaluate it on both public datasets and real-world anomalies, demonstrating state-of-the-art detection and strong transfer to unseen wireless environments. We release the annotated testbed dataset to support further research \cite{anonymous_prisma_datasets}.

\begin{figure}[t]
    \centering
    \includegraphics[width=\columnwidth]{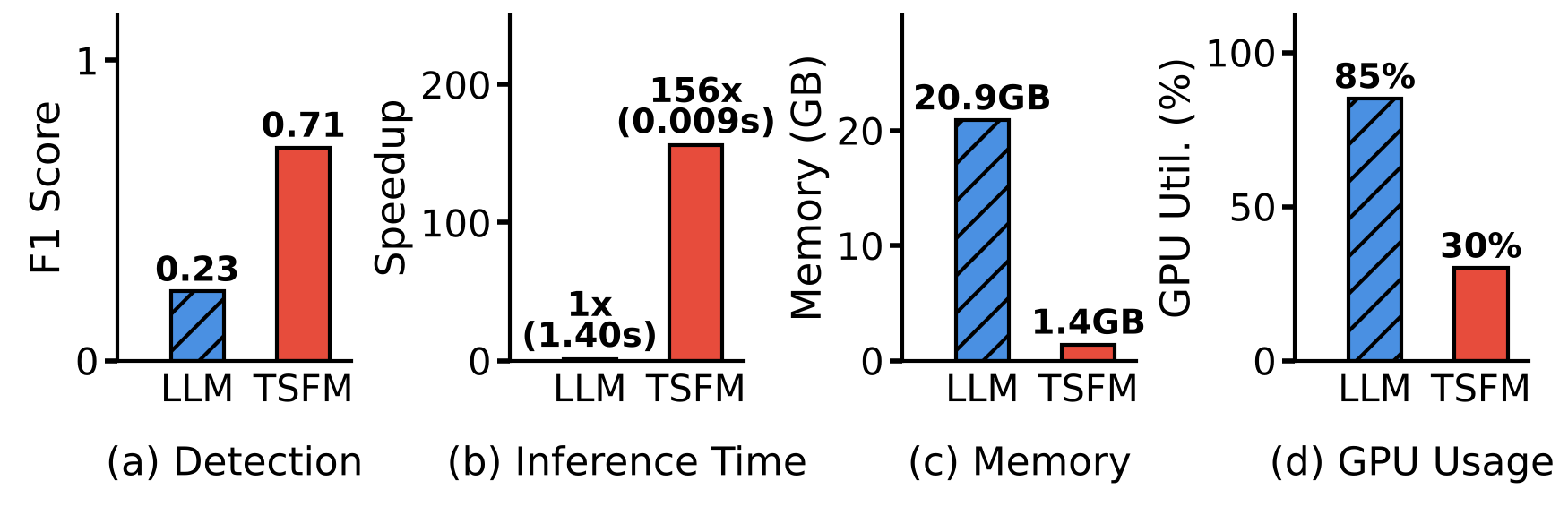}
    \vspace{-1.8em}
    \caption{Detection performance and system overhead comparison between Gemma-3 \cite{gemma} and MOMENT \cite{moment}.}
    \label{fig:motivation_results}
    \vspace{-1.5em}
\end{figure}

\section{Related Work}
\noindent \textbf{1) Single-Purpose Anomaly Detection.} A substantial body of work targets anomaly detection for narrowly defined operational objectives such as mobility management (e.g., handover failures \cite{ad_6}) and resource management (e.g., anomalous traffic \cite{ad_2}, resource starvation \cite{ad_5, ad_7}), to name a few. These methods rely on a small, handcrafted set of application-specific KPIs, selected heuristically on a case-by-case basis rather than through a systematic characterization of overall RAN behavior. As a result, they do not constitute a holistic detection framework capable of identifying the broader range of anomalies that arise across diverse RAN deployments.

\noindent \textbf{2) Learning-Based Modeling Approaches.} A second line of work moves beyond single-purpose detectors by adopting general-purpose deep learning models, broadly divided into (i) prediction-based methods based on temporal models, where anomalies are identified through prediction deviations \cite{reconstr_1, GDN}, and (ii) reconstruction-based methods that learn representations of normal behavior and detect anomalies via reconstruction error \cite{reconstr_2, TranAD, VAE-LSTM, spotlight}. Despite achieving strong detection performance, these approaches generalize poorly, as their restricted expressiveness leaves them unable to adapt to previously unseen network environments. Foundation models, owing to large-scale pretraining, exhibit the representational capacity needed to overcome this limitation, yet no complete solution has been developed to leverage this capability.

\noindent \textbf{3) Explainability and Root Cause Analysis.} Even when detection is accurate, operators still need to know why an anomaly occurred, a question the methods above leave unanswered. Existing work primarily employs model-agnostic or feature-attribution techniques \cite{shap} to identify the KPIs contributing to a decision \cite{explain5,reconstr_4,reconstr_3,spotlight}. Pinpointing the actual cause, however, requires evidence along two complementary dimensions: the specific KPIs affected and the temporal segments over which the anomaly unfolds. Existing approaches fall short on both: they yield coarse-grained feature-importance rankings that do not translate into actionable evidence of how or when the anomaly occurred, and their outputs remain unstructured rather than organized into human-readable natural language that engineers could readily act upon under time-critical conditions. 
\begin{figure}[t]
    \centering
    \includegraphics[width=0.75\columnwidth]{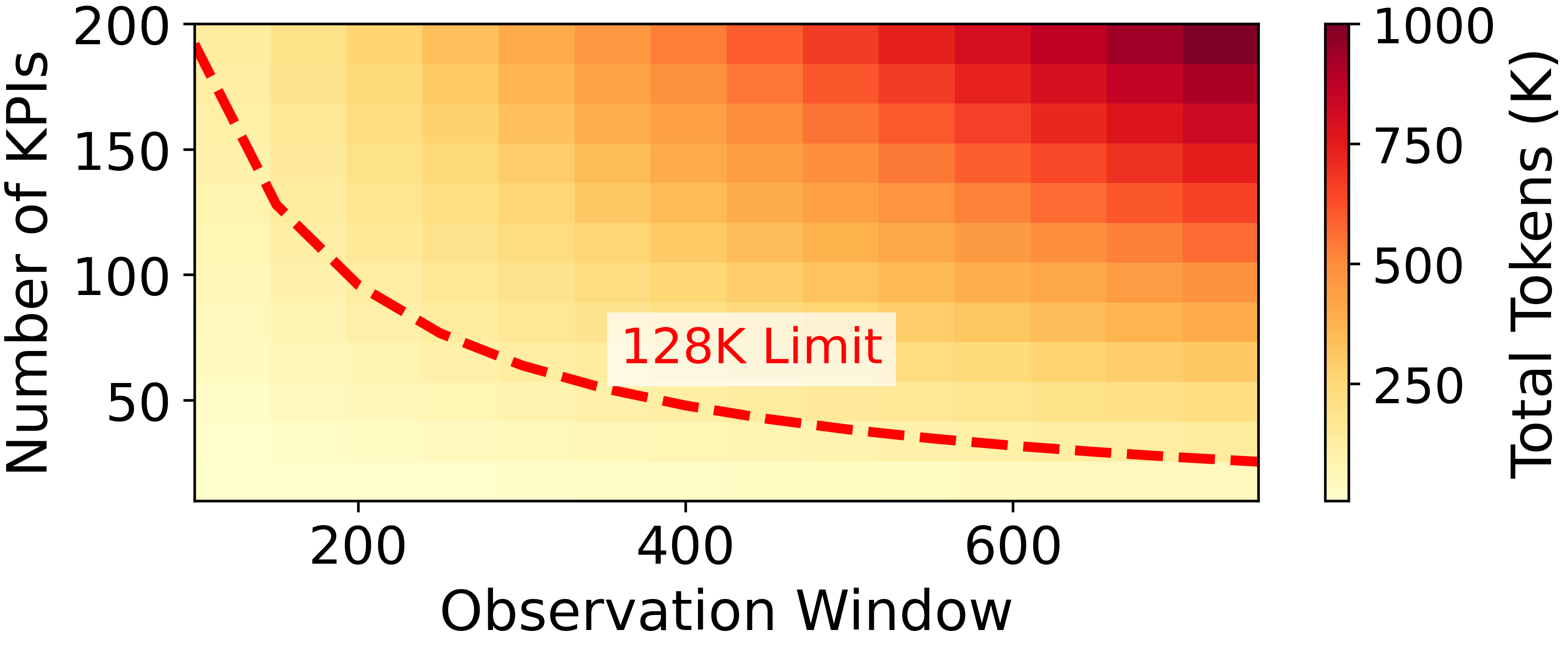}
    \caption{Raw multivariate RAN telemetry quickly exceeds the context window of modern LLMs.}
    \label{fig:token_heatmap}
    \vspace{-1.5em}
\end{figure}

\section{Motivation}
\label{sec:motivation}
\noindent Motivated by the limitations outlined above, we envision \textit{foundation models} as a promising paradigm shift for advancing anomaly detection and diagnosis in Open RAN: large-scale self-supervised pretraining yields representations that transfer across domains and modalities, from language \cite{foundation_models, gpt} to images \cite{vision}, time series \cite{moment}, and speech \cite{speech}. Whether such transferable representations generalize to RAN telemetry for anomaly detection and diagnosis, however, remains \textit{unclear}. To investigate this, we conduct an empirical study on the TelecomTS dataset \cite{telecomts} (see §\ref{eval:datasets}) comparing two state-of-the-art foundation models: Gemma-3 27B \cite{gemma}, a large language model, and MOMENT 0.385B \cite{moment}, a time-series foundation model. We compare them along three dimensions: \emph{detection quality}, \emph{system cost} under real-time and resource constraints, and the \emph{faithfulness} of root-cause reports generated directly from raw multivariate RAN telemetry. 

\noindent  \textbf{Observations.} Along all three dimensions, neither model suffices alone, and their failure modes are complementary. First, on detection quality, the LLM performs poorly (F1 $=0.23$), whereas the TSFM reaches F1 $=0.71$ (Fig.~\ref{fig:motivation_results}(a)) despite never having seen RAN data: general-purpose pretraining alone does not yield reliable RAN anomaly detection, but positions the TSFM as the stronger foundation for domain adaptation. Second, the same ordering holds for system cost. The LLM requires 1.40\,s per inference against 0.009\,s for the TSFM ($156\times$, Fig.~\ref{fig:motivation_results}(b)), 20.9\,GB of GPU memory against 1.4\,GB (Fig.~\ref{fig:motivation_results}(c)), and 85\% GPU utilization against 30\% (Fig.~\ref{fig:motivation_results}(d)), overheads incompatible with the sub-second latency and constrained compute footprint of RAN edge deployments. Turning to faithfulness, the TSFM does not even produce an explanation, outputting only an anomaly score, whereas the LLM is limited first at its input: as the number of monitored KPIs and the temporal horizon grow, tokenized telemetry outgrows the context size of modern LLMs (Fig.~\ref{fig:token_heatmap}), truncating the observation window and risking omission of the anomalous interval. And even when the telemetry fits, fluency does not imply faithfulness: the LLM describes RSRP and UL SNR as flat despite an 11.0\,dB RSRP drop and a 21.8\,dB UL SNR decrease over the trace (Fig.~\ref{fig:rca_comparison}(a)--(b)), undermining its reliability for root-cause analysis.

\section{\texttt{PRISMA} Architecture}
\label{prisma_architecture}

\begin{figure}[!t]
    \centering
    \includegraphics[width=0.85\columnwidth]{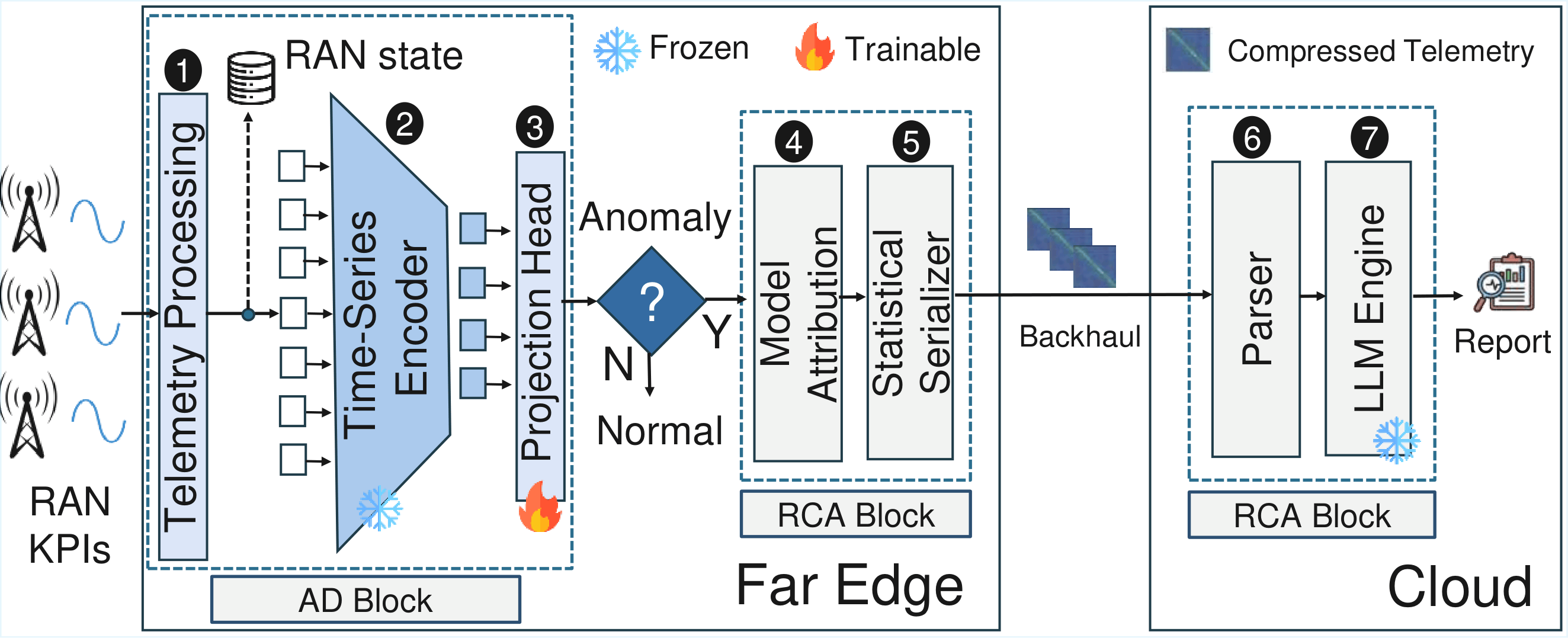}
     \vspace{-0.3em}
    \caption{System architecture of \texttt{PRISMA}.}
    \label{fig:system_architecture}
    \vspace{-1.6em}
\end{figure}

\noindent We design \texttt{PRISMA} to overcome these limitations. Specifically, \texttt{PRISMA} is a system that reconciles the complementary strengths of temporal representation learning and language-based reasoning through an end-to-end and unified detection-to-diagnosis design spanning two coupled blocks, the Anomaly Detection (\textit{AD}) block and the Root Cause Analysis (\textit{RCA}) block, as illustrated in Fig.~\ref{fig:system_architecture}. The \textit{AD} block operates at the edge for real-time anomaly detection, anchored by a lightweight time-series encoder that learns high-dimensional, generalizable temporal representations of the network state. Upon detecting an anomaly, \texttt{PRISMA} invokes the \textit{RCA} block, distributed across the edge--cloud continuum, to perform fine-grained diagnostic analysis without transmitting raw telemetry: only the evidence relevant to the anomaly is extracted and compressed at the edge, substantially reducing the volume of data forwarded for diagnosis without sacrificing diagnostic fidelity. This design renders \texttt{PRISMA} backbone-agnostic: it operates out of the box with any off-the-shelf, instruction-following LLM, requiring no domain-specific fine-tuning.

\noindent{\textbf{System Execution.}} \texttt{PRISMA} aggregates telemetry continuously collected from distributed cell sites and forwards it to the \textit{AD} block, which \bstep{1} cleans, aligns, and segments the multivariate KPIs into fixed-length temporal windows, \bstep{2} encodes them into a latent representation via the \emph{Time-Series Encoder}, and \bstep{3} produces the anomaly decision via the \emph{Projection Head}. Upon detecting anomalous behavior, \texttt{PRISMA} activates the \textit{RCA} block, which \bstep{4} attributes the decision to the most influential KPIs and temporal segments, \bstep{5} serializes the corresponding telemetry into a compact representation, \bstep{6} parses this information into a structured diagnostic prompt, and \bstep{7} passes it to the \emph{LLM Engine}, which diagnoses the underlying cause of the anomaly and produces the final, human-interpretable root-cause analysis report.

\subsection{Anomaly Detection (AD) Block}
\label{sec:ad_block}

\noindent{\textbf{Telemetry Processing module.}} The \textit{Telemetry Processing} module cleans and temporally aligns multivariate RAN telemetry. Let $X \in \mathbb{R}^{C \times T}$ denote the aggregated telemetry collected from a single cell, consisting of $C$ channels\footnote{The terms \emph{KPIs} and \emph{channels} are used interchangeably.} observed over a window of length $T$. The module first removes channels whose fraction of missing samples exceeds a threshold $\lambda$. Since channels may be reported at heterogeneous sampling rates, the remaining channels are temporally synchronized and resampled to contain the same number of samples. Missing values introduced during this process are reconstructed via linear interpolation, yielding a synchronized multivariate representation.
After synchronization, each channel is partitioned into non-overlapping temporal windows, referred to as \emph{patches}, of length $P$. Each channel $c$ is divided into $N=\lfloor T/P \rfloor$ patches, where the $i$-th patch is defined as $x_c^{(i)}=X_{c,(i-1)P+1:iP} \in \mathbb{R}^{1 \times P}$. When telemetry from multiple cells is available, the same pipeline is applied independently for each cell.

\noindent{\textbf{Time-Series Encoder module.}} The \textit{Time-Series Encoder}
converts the received patches into high-dimensional embeddings that capture
temporal dynamics, producing a compact representation of the current RAN state
for downstream anomaly detection. Each patch $x_c^{(i)}$ is normalized and
projected into a $d$-dimensional latent space through a linear embedding layer,
producing a patch representation $z_c^{(i)} \in \mathbb{R}^{1 \times d}$. The $N$
patch embeddings of channel $c$ are then arranged into a sequence
$Z_c \in \mathbb{R}^{N \times d}$, augmented with positional embeddings to
preserve temporal ordering, and passed to the encoder composed of $L$ stacked
Transformer layers \cite{vaswani2017attention}. Each layer applies multi-head
self-attention with $H$ heads followed by a position-wise feed-forward network,
with residual connections and normalization around each sub-layer. Within each
layer, the sequence is projected into queries, keys, and values as
$Q = Z_cW_Q$, $K = Z_cW_K$, and $V = Z_cW_V$, where
$W_Q, W_K, W_V \in \mathbb{R}^{d \times d}$ are learned projection matrices, and
scaled dot-product attention
$\mathrm{Attn}(Q,K,V)=\mathrm{softmax}\!\left(QK^\top/\sqrt{d}\right)V$ allows
each patch to attend to all others in the sequence; head outputs are concatenated
and linearly projected to form the layer output. A global representation of the
telemetry window is finally obtained through mean aggregation over patches and
channels, $z=\frac{1}{CN}\sum_{c=1}^{C}\sum_{i=1}^{N}\tilde{Z}_{c,i} \in
\mathbb{R}^{1 \times d}$, where $\tilde{Z}_c$ denotes the contextualized
embeddings of channel $c$. Since this aggregation is invariant to $C$, the same encoder operates across
deployments monitoring different numbers of channels.

\noindent{\textbf{Projection Head module.}} Finally, the \textit{Projection Head} module maps the global representation $z \in \mathbb{R}^{1 \times d}$ into anomaly predictions through multiple task-specific prediction heads, each composed of $M$ stacked linear layers, allowing \texttt{PRISMA} to support different classification granularities, such as binary anomaly detection or fine-grained anomaly categorization, on top of the same shared latent representation $z$.

\subsection{Root Cause Analysis (RCA) Block}
\label{sec:rca_block}

\noindent{\textbf{Model Attribution module.}} Upon detecting an anomaly, \texttt{PRISMA} forwards the telemetry $X$ to the \textit{Model Attribution} module, which identifies the channels and temporal patches that most strongly influenced the decision produced by the \textit{AD} block. The module employs a post-hoc, architecture-agnostic perturbation strategy along two complementary dimensions, the \emph{spatial} (channels) and \emph{temporal} (patches), based on the intuition that perturbing information relevant to the anomaly decision should degrade the resulting output.

Along the spatial dimension, channel importance is quantified relative to the scalar anomaly score $s_{\mathrm{base}} \in [0,1]$ produced by the \textit{Projection Head} for the input telemetry window $X$, where higher values indicate a higher likelihood of anomalous behavior. For each channel $c$, a perturbed input is constructed by replacing $c$  with a reference signal $\mu$, yielding a perturbed anomaly score $s_{\mathrm{pert}}^{(c)}$ and a corresponding degradation $\Delta_c = s_{\mathrm{base}} - s_{\mathrm{pert}}^{(c)}$ that reflects the channel's influence on the anomaly decision. Channels are ranked according to $\Delta_c$, and the top-$K$ are retained as the informative set $\hat{\mathcal{C}}$.

Along the temporal dimension, importance is assessed for each channel $c \in \hat{\mathcal{C}}$ by combining two complementary signals. The first is derived from the patch-level attention scores produced by the Transformer encoder of the \textit{AD} block: letting $\bar{A}$ denote the attention matrix averaged across all layers and heads, a scalar importance score is assigned to each patch based on how strongly other patches attend to it. Since attention weights alone do not necessarily reflect causal importance, this signal is complemented by patch occlusion, in which each patch $x_c^{(i)}$ is temporarily masked and the resulting degradation in the anomaly score is measured, with the largest degradations indicating the most temporally important patches. The two signals are combined and filtered to obtain the final set of important patches $\hat{\mathcal{P}}$, which, since each patch corresponds to a fixed temporal window of length $P$, directly identifies the time segments during which the anomalous behavior occurred. The module therefore outputs the top-$K$ informative channels $\hat{\mathcal{C}}$ together with the important temporal patches $\hat{\mathcal{P}}$.

\noindent{\textbf{Statistical Serializer module.}} Building on this output, the \textit{Statistical Serializer} module converts the informative channels $\hat{\mathcal{C}}$ into a compact representation that reduces the computational and communication overhead of forwarding telemetry for diagnosis. For each channel $c \in \hat{\mathcal{C}}$, let $x_c \in \mathbb{R}^{T}$ denote the corresponding telemetry signal over the observation window. The serializer first computes summary statistics defined as
$\phi(x_c) = \{\bar{x}_c, \sigma_c, x_{c,\min}, x_{c,\max}\}$,
where $\bar{x}_c$, $\sigma_c$, $x_{c,\min}$, and $x_{c,\max}$ denote the mean, standard deviation, minimum, and maximum of the channel signal. Since these aggregate statistics discard the temporal structure of the signal, the serializer further augments them with temporal snapshots sampled at regular intervals defined by a stride $\eta$, producing a sequence of anchors $\mathcal{A}_{\eta} = \{0, \eta, 2\eta, \ldots\}$ over the observation window.

\noindent{\textbf{Parser module.}} The \textit{Parser} module then constructs a compact diagnostic prompt that enables the \textit{LLM Engine} to perform root-cause analysis, aggregating the representation produced by the \textit{Statistical Serializer} with the attribution outputs generated by the \textit{Model Attribution} module. It organizes this information into a structured textual representation of the anomalous network state, incorporates telemetry summaries derived from the serialized channel statistics and sampled temporal anchors, and augments the result with anomaly context describing the informative channels $\hat{\mathcal{C}}$ and temporal patches $\hat{\mathcal{P}}$ that most strongly influenced the anomaly decision. This combination of statistical, temporal, and attribution context keeps the prompt compact yet information-dense, allowing the \textit{LLM Engine} to reason over the anomalous network state without exceeding its context window. The prompt template used in \texttt{PRISMA} is available in \cite{anonymous_prisma_datasets}.

\noindent{\textbf{LLM Engine.}} Finally, the \textit{LLM Engine} leverages the constructed prompt as a curated context that consolidates the most relevant evidence surrounding the anomaly, guiding its internal reasoning to generate the final RCA report. Notably, rather than relying on a specific model's capacity to compensate for a poorly structured prompt, \texttt{PRISMA} shifts this burden upstream to the previous modules, rendering the \textit{LLM Engine} agnostic to the choice of backbone. Consequently, \texttt{PRISMA} can accommodate any instruction-following language model, allowing operators to select a backbone according to cost, latency, or licensing considerations, while consistently producing a human-interpretable diagnostic report that explains the likely cause of the detected anomaly.

\section{System Implementation}

\label{sec:system_implementation}
\noindent\textbf{Prototype Implementation.} \texttt{PRISMA} is implemented in approximately $2{,}000$ lines of Python and Shell code. Core system components are written in PyTorch, while shell scripting was employed to collect fine-grained runtime resource metrics.

\begin{figure}[t]
\centering
\begin{minipage}{0.42\columnwidth}
    \centering
    \includegraphics[width=0.92\linewidth]{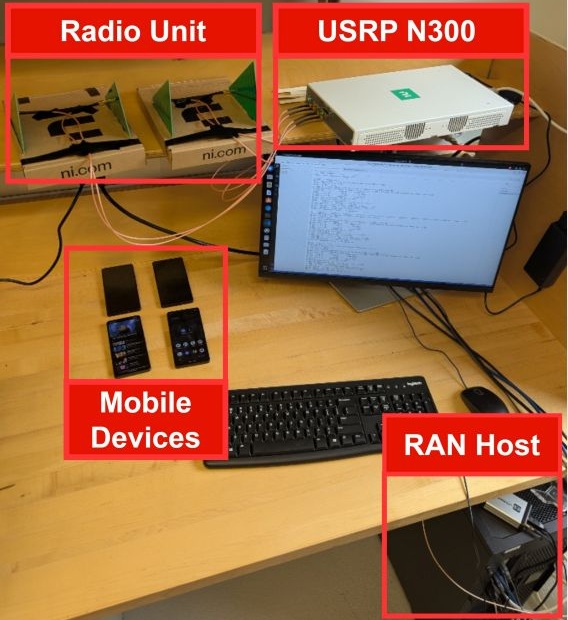}\\
    \vspace{-0.2em}
    \textbf{(a)} 5G RAN.
\end{minipage}\hspace{3mm}%
\begin{minipage}{0.42\columnwidth}
    \centering
    \includegraphics[width=0.92\linewidth]{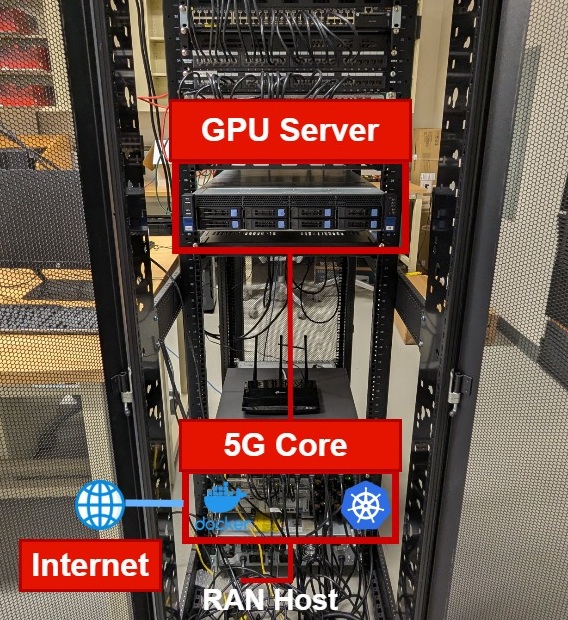}\\
    \vspace{-0.2em}
    \textbf{(b)} 5G Core Network.
\end{minipage}
\caption{Proof-of-concept over-the-air 5G testbed.}
\label{fig:testbed}
\vspace{-2em}
\end{figure}

\noindent\textbf{System Integration.} \texttt{PRISMA} is integrated into a proof-of-concept Open RAN testbed, illustrated in Fig.~\ref{fig:testbed}. The testbed comprises two  servers hosting the RAN, core network, and RAN Intelligent Controller (RIC) components, together with a Software-Defined Radio (SDR) frontend (Ettus USRP N300). Each server runs Ubuntu~22.04 and is equipped with an Intel Core i9-14900KF processor and 64~GB of RAM, while a separate GPU server hosts four NVIDIA RTX A6000 GPUs with 48~GB of memory each. Fronthaul and backhaul connectivity are provided through two separate 10~GbE Ethernet links. The RAN and User Equipment (UE) are implemented using the srsRAN software stack, the core network is provided by Open5GS, and the RIC by the O-RAN Software Community (OSC). Over-the-air transmissions operate in FDD band~n7 with a 10~MHz channel bandwidth, a downlink carrier at 2680~MHz, an uplink carrier at 2560~MHz, a radio frame duration of 10~ms, and a subcarrier spacing of 15~kHz.

\noindent\textbf{System Realization.} \texttt{PRISMA} is realized within the OSC RIC through a combination of an xApp and an rApp. The \textit{AD} block, together with the \textit{Model Attribution} and \textit{Statistical Serializer} modules, is instantiated as an xApp in the Near-RT RIC to perform real-time anomaly detection, while the remaining modules of the \textit{RCA} block are instantiated as an rApp in the Non-RT RIC to perform root-cause analysis. The xApp continuously collects telemetry over the E2 interface and, upon detecting an anomaly, triggers the rApp to retrieve the compressed telemetry and invoke the \textit{LLM Engine} to generate the root-cause analysis report.

\section{Evaluation Setup}
\label{tfm_eval}

\subsection{Datasets}
\label{eval:datasets}

 \noindent We evaluate \texttt{PRISMA} using publicly available large-scale datasets collected from operational Open RAN deployments. 

\noindent\textbf{I) SpotLight Dataset}~\cite{spotlight}.
The SpotLight dataset is the largest publicly available Open RAN dataset collected from an enterprise-grade deployment. Telemetry is extracted from the virtualized RAN components and includes cross-layer radio and system-level KPIs aggregated at 100\,ms granularity, resulting in more than 200 channels.  Traces are collected under realistic multi-UE conditions with diverse traffic profiles, yielding 77 million measurement samples that cover both normal operation and multiple anomaly scenarios, including CPU contention, radio interference, and network congestion. The reported KPIs are aggregated across all UEs, enabling evaluation of the anomaly detection performance of \texttt{PRISMA}.

\noindent\textbf{II) TelecomTS Dataset}~\cite{telecomts}. The TelecomTS dataset comprises fine-grained link-layer telemetry collected from an experimental Open RAN deployment, providing multivariate RAN measurements at a resolution of 100\,ms. A key characteristic of TelecomTS, crucial to our evaluation, is the availability of explicit, ground-truth textual descriptions linking anomalous events to their underlying root causes. The dataset includes both real and synthetic anomalies, each accompanied by metadata specifying the affected KPIs and corresponding temporal boundaries. TelecomTS is therefore employed primarily to evaluate the quality and factual accuracy of the root-cause analysis reports generated by \texttt{PRISMA}.

\subsection{Configuration and Training Settings}
\label{eval:configuration_training_settings}

\noindent{\textbf{I) Anomaly Detection (AD) Block Configuration.}}
The \textit{Telemetry Processing} module filters channels whose fraction of missing samples exceeds a ratio $\lambda = 0.5$. Input channels observed over a window of length $T=512$ measurements are then temporally aligned to a fixed input length: shorter sequences are linearly interpolated, while longer sequences are sub-sampled accordingly. The processed telemetry is subsequently partitioned into non-overlapping patches of length $P=8$, resulting in $N=64$ patches per channel. The \textit{Time-Series Encoder} employs the encoder of the pretrained MOMENT \cite{moment} time-series foundation model, selected for its state-of-the-art performance and compact computational footprint. Patches are normalized using reversible instance normalization to mitigate distribution shift, and are subsequently projected to an embedding dimension of $d \in \{\underline{512}, 768, \overline{1024}\}$, depending on the selected encoder variant.

We consider three encoder configurations corresponding to different model scales depending on available compute. Specifically, the \texttt{AD-Base} ($\underline{\texttt{AD-Small}}$, $\overline{\texttt{AD-Large}}$) model uses $L = 12$ ($\underline{6}$, $\overline{24}$) Transformer layers, an embedding dimension of $d = 768$ ($\underline{512}$, $\overline{1024}$), $H = 12$ ($\underline{8}$, $\overline{16}$) attention heads, and a feed-forward dimension of $3072$ ($\underline{2048}$, $\overline{4096}$), resulting in 125 ($\underline{40}$, $\overline{385}$) million parameters. Unless otherwise stated, all results reported in the evaluation section (§\ref{sec:evaluation_results}) use the \texttt{AD-Base} configuration, which offers a favorable trade-off between detection performance and computational efficiency, as later confirmed by the fine-tuning comparison in Fig.~\ref{fig:training_summary}(b). Sinusoidal absolute positional encodings are used to preserve temporal ordering across the patches. Finally, the \textit{Projection Head} module utilizes a single linear classification layer ($M=1$) that maps the embedding dimension $d$ to dataset-specific prediction targets, producing 4 output classes for the SpotLight dataset and 2 output classes for TelecomTS.

\noindent{\textbf{II) Root Cause Analysis (RCA) Block Configuration.}}
In the \textit{Model Attribution} module, each channel is replaced with a zero-valued reference signal $\mu = 0$, and the resulting anomaly score degradation is used to rank the channels. The top-$K=10$ channels are retained as the informative set $\hat{\mathcal{C}}$. Patches whose occlusion degradation exceeds the $75^{\text{th}}$ percentile are selected, while attention-based importance scores are thresholded at the $90^{\text{th}}$ percentile, and the resulting patches are merged to form the final set of important temporal patches $\hat{\mathcal{P}}$. The \textit{Statistical Serializer} samples temporal snapshots across the observation window using a stride of $\eta=32$. These thresholds are selected via a hyperparameter search over the TelecomTS validation split, maximizing the diagnostic accuracy of the generated RCA reports. For the \textit{LLM Engine}, we evaluate backbones spanning the Gemma \cite{gemma}, Ministral \cite{liu2026ministral}, and Qwen \cite{qwen} families, and adopt \textit{Gemma-3} as the default backbone based on its strong performance (§\ref{sec:root_cause_analysis}).

\noindent{\textbf{III) Anomaly Detection (AD) Block Training.}}
We fully fine-tune the \textit{AD} block end-to-end by jointly training the \textit{Time-Series Encoder} and the \textit{Projection Head} for anomaly classification. The \textit{AD} block is trained on the SpotLight dataset, using a 70\%/30\% train--test split, ensuring that samples from all classes are present in both partitions while preserving temporal ordering. Fine-tuning is performed for 5 epochs with a batch size of 32 under a standard cross-entropy loss objective, using the Adam optimizer together with a OneCycle learning-rate scheduler, with an initial learning rate of $1\times10^{-5}$ and a maximum learning rate of $1\times10^{-4}$. Finally, Fig.~\ref{fig:training_summary}(a) illustrates the training loss for the \textit{AD} block across all variants.

\subsection{Baselines}
\noindent\textbf{I) Anomaly Detection Baselines.} Following prior work \cite{spotlight}, we adopt state-of-the-art anomaly detection baselines covering prediction-based and reconstruction-based learning methods, along with a statistical approach. We consider prediction-based baselines, including \textit{GDN} \cite{GDN} and \textit{LSTM-PRED} \cite{reconstr_1}. We also consider reconstruction-based approaches, such as \textit{TranAD} \cite{TranAD}, \textit{MADGAN} \cite{reconstr_5}, \textit{LSTM-AE} \cite{reconstr_2}, \textit{VAE-LSTM} \cite{VAE-LSTM}, and \textit{SpotLight} \cite{spotlight}. Finally, we include a \textit{Z-score detector} \cite{statistical_approaches_1} that evaluates sliding windows and flags samples whose normalized deviation exceeds one standard deviation.

\noindent\textbf{II) Root-Cause Analysis Baselines.}
To evaluate \texttt{PRISMA} for root-cause analysis, we compare it against three baselines that differ in how the telemetry context is constructed for the \textit{LLM Engine}, isolating the contribution of \texttt{PRISMA}. $\text{RCA}_{\text{Raw}}$ feeds raw telemetry to the \textit{LLM Engine}. $\text{RCA}_{\text{Sampling}}$ applies sampling (stride $\eta=32$) to reduce the telemetry before inference. $\text{RCA}_{\text{Serialization}}$ further applies the \textit{Statistical Serializer} to convert the sampled telemetry into a structured summary, while $\text{RCA}_{\text{PRISMA}}$ uses all modules of the \textit{RCA} block. Finally, all variants share the same parser and \textit{Gemma-3} backbone.

\subsection{Evaluation Metrics}
\noindent\textbf{I) Anomaly Detection Metrics.} 
Given the class imbalance in the employed datasets, we report precision, recall, and F1-score \cite{anomaly_detection_metrics}, which better capture detection performance under skewed distributions, consistent with prior work.

\begin{table*}[t]
\centering
\footnotesize
\setlength{\tabcolsep}{3.2pt}
\renewcommand{\arraystretch}{1.05}
\newcommand{\valpm}[2]{#1\,{\tiny$\pm$#2}}
\begin{tabular}{lccccccccccccccc}
\toprule
& \multicolumn{3}{c}{\textbf{Radio}}
& \multicolumn{3}{c}{\textbf{MAC}}
& \multicolumn{3}{c}{\textbf{Network}}
& \multicolumn{3}{c}{\textbf{PDCP}}
& \multicolumn{3}{c}{\textbf{Overall}} \\
\cmidrule(lr){2-4}
\cmidrule(lr){5-7}
\cmidrule(lr){8-10}
\cmidrule(lr){11-13}
\cmidrule(lr){14-16}
\textbf{Method}
& Precision & Recall & F1
& Precision & Recall & F1
& Precision & Recall & F1
& Precision & Recall & F1
& Precision & Recall & F1 \\
\midrule
Z-Score \cite{statistical_approaches_1}
& 0.23 & 0.73 & 0.35
& 0.07 & 0.91 & 0.13
& 0.03 & 0.91 & 0.06
& 0.21 & 0.72 & 0.33
& \valpm{0.13}{0.05} & \valpm{0.81}{0.02} & \valpm{0.21}{0.03} \\
GDN \cite{GDN}
& 0.27 & 0.82 & 0.41
& 0.35 & 0.84 & 0.49
& 0.06 & 0.15 & 0.08
& 0.54 & 0.85 & 0.66
& \valpm{0.30}{0.02} & \valpm{0.66}{0.01} & \valpm{0.41}{0.02} \\
LSTM-PRED \cite{reconstr_1}
& 0.22 & 0.83 & 0.34
& 0.05 & \textbf{1.00} & 0.10
& 0.02 & \textbf{0.98} & 0.05
& 0.23 & \textbf{0.98} & 0.37
& \valpm{0.13}{0.07} & \valpm{0.94}{0.01} & \valpm{0.21}{0.06} \\
TranAD \cite{TranAD}
& 0.71 & 0.91 & 0.80
& 0.76 & \textbf{1.00} & 0.86
& 0.59 & 0.80 & 0.68
& 0.79 & 0.97 & 0.87
& \valpm{0.71}{0.02} & \valpm{0.92}{0.01} & \valpm{0.80}{0.02} \\
MADGAN \cite{reconstr_5}
& 0.69 & 0.85 & 0.76
& 0.74 & \textbf{1.00} & 0.85
& 0.61 & 0.75 & 0.67
& 0.68 & 0.92 & 0.78
& \valpm{0.68}{0.03} & \valpm{0.88}{0.01} & \valpm{0.77}{0.01} \\
LSTM-AE \cite{reconstr_2}
& 0.21 & 0.89 & 0.34
& 0.05 & 0.99 & 0.10
& 0.02 & \textbf{0.98} & 0.05
& 0.22 & \textbf{0.98} & 0.36
& \valpm{0.12}{0.08} & \valpm{0.96}{0.01} & \valpm{0.21}{0.06} \\
VAE-LSTM \cite{VAE-LSTM}
& 0.63 & \textbf{1.00} & 0.77
& 0.58 & \textbf{1.00} & 0.74
& 0.26 & 0.81 & 0.40
& 0.52 & 0.93 & 0.66
& \valpm{0.48}{0.02} & \valpm{0.93}{0.01} & \valpm{0.63}{0.02} \\
SpotLight \cite{spotlight}
& 0.95 & 0.93 & 0.94
& 0.93 & \textbf{1.00} & 0.96
& 0.94 & 0.92 & 0.93
& \textbf{1.00} & 0.93 & 0.96
& \valpm{0.96}{0.01} & \valpm{0.95}{0.01} & \valpm{0.95}{0.01} \\
\midrule
\textbf{PRISMA}
& \textbf{0.98} & 0.99 & \textbf{0.99}
& \textbf{0.99} & 0.98 & \textbf{0.98}
& \textbf{0.97} & \textbf{0.98} & \textbf{0.98}
& 0.99 & \textbf{0.98} & \textbf{0.99}
& \textbf{\valpm{0.98}{0.01}} & \textbf{\valpm{0.99}{0.00}} & \textbf{\valpm{0.98}{0.01}} \\
\bottomrule
\end{tabular}
\vspace{-0.5em}
\caption{Precision, Recall, and F1-score for the 5-UE scenario of the SpotLight \cite{spotlight} dataset across all anomaly types.}
\label{tab:5ue_all_anomalies}
\vspace{-1.9em}
\end{table*}

\noindent \textbf{II) Root-Cause Analysis Metrics.}
We evaluate generated RCA reports along two complementary dimensions. First, we assess \textit{numerical faithfulness} through a human-in-the-loop evaluation: a domain expert extracts the min/max value for every KPI referenced in a report and compares it against the ground-truth telemetry, yielding the \textit{Relative KPI Deviation} $\frac{|v-\hat{v}|}{v_{\max}^{(k)}-v_{\min}^{(k)}}\times 100$ and \textit{Absolute KPI Deviation} $|v-\hat{v}|$, where $v$ and $\hat{v}$ denote the ground-truth and reported values of KPI $k$, and $v_{\max}^{(k)}$, $v_{\min}^{(k)}$ its ground-truth range over the window, computed only over instances with a concrete numerical value.

Second, we adopt the \textit{LLM-as-a-Judge} paradigm~\cite{li2025generation}, using an ensemble of four ORANSight~\cite{gajjar2025oransight} models, domain-adapted on RAN-specific text corpora and spanning distinct backbone families to mitigate self-preference bias. For each anomaly instance, each of the four judges independently compares the report generated by $\text{RCA}_{\text{PRISMA}}$ against one of the baselines introduced above, along three criteria: granularity (specific KPIs and time segments referenced), traceability (grounded in supporting evidence), and actionability (helps an engineer pinpoint the failure mode). Each judge issues a verdict for $\text{RCA}_{\text{A}}$, $\text{RCA}_{\text{B}}$, or \texttt{None} if neither output is factually grounded, and a consensus is reached via majority voting, an approach we refer to as \textit{RCA-Jury}. The jury's verdicts are further validated through a human-in-the-loop assessment, confirming their overall alignment with human judgment. This yields three metrics: the \textit{win rate}, the preference rate among non-tied instances; the \textit{RCAScore}, the proportion of instances where the jury selected a valid output over \texttt{None}; and the \textit{Tie Rate}, the fraction of instances without a majority verdict.

\section{Evaluation Results}
\label{sec:evaluation_results}

\noindent Our evaluation is guided by the following research questions:

\noindent\textbf{RQ1:}
Does the proposed framework accurately detect anomalies across diverse operational scenarios (§\ref{sec:generalization}--§\ref{sec:real_evaluation})?

\noindent\textbf{RQ2:}
How well does the framework generalize to unseen environments and anomaly patterns (§\ref{sec:generalization}--§\ref{sec:real_evaluation})?

\noindent\textbf{RQ3:}
To what extent does the framework provide interpretable and accurate root-cause diagnostics (§\ref{sec:root_cause_analysis})?

\noindent\textbf{RQ4:}
What resource and communication overheads does the proposed framework introduce (§\ref{sec:sys_overhead}--§\ref{sec:net_overhead})?

\subsection{Anomaly Detection Performance}

\noindent{\textbf{I) Detection Accuracy.}}
\label{sec:rq1_perf_1}
To evaluate the detection performance of \texttt{PRISMA}, we leverage the SpotLight dataset as the primary benchmark due to its large number of samples and the wide range of anomalies it contains. Similar to \cite{spotlight}, we focus on the 5-UE scenario, which includes four anomaly classes (Radio, MAC, Network, PDCP) and represents a realistic multi-UE setting. As illustrated in Table~\ref{tab:5ue_all_anomalies}, \texttt{PRISMA} consistently achieves the best overall detection performance, outperforming all baselines by leveraging its rich representations learned during large-scale pretraining and subsequent adaptation to the Open RAN domain. While several methods achieve high recall, they exhibit substantially lower precision, indicating elevated false-alarm rates. Learning-based approaches generally outperform the statistical baseline, highlighting the difficulty of modeling RAN telemetry using simple distributional assumptions. Nevertheless, prediction- and reconstruction-based methods still struggle under the non-stationary RAN data.

\begin{figure}[t]
\centering
\begin{subfigure}[t]{0.48\columnwidth}
    \centering
    \includegraphics[width=\linewidth]{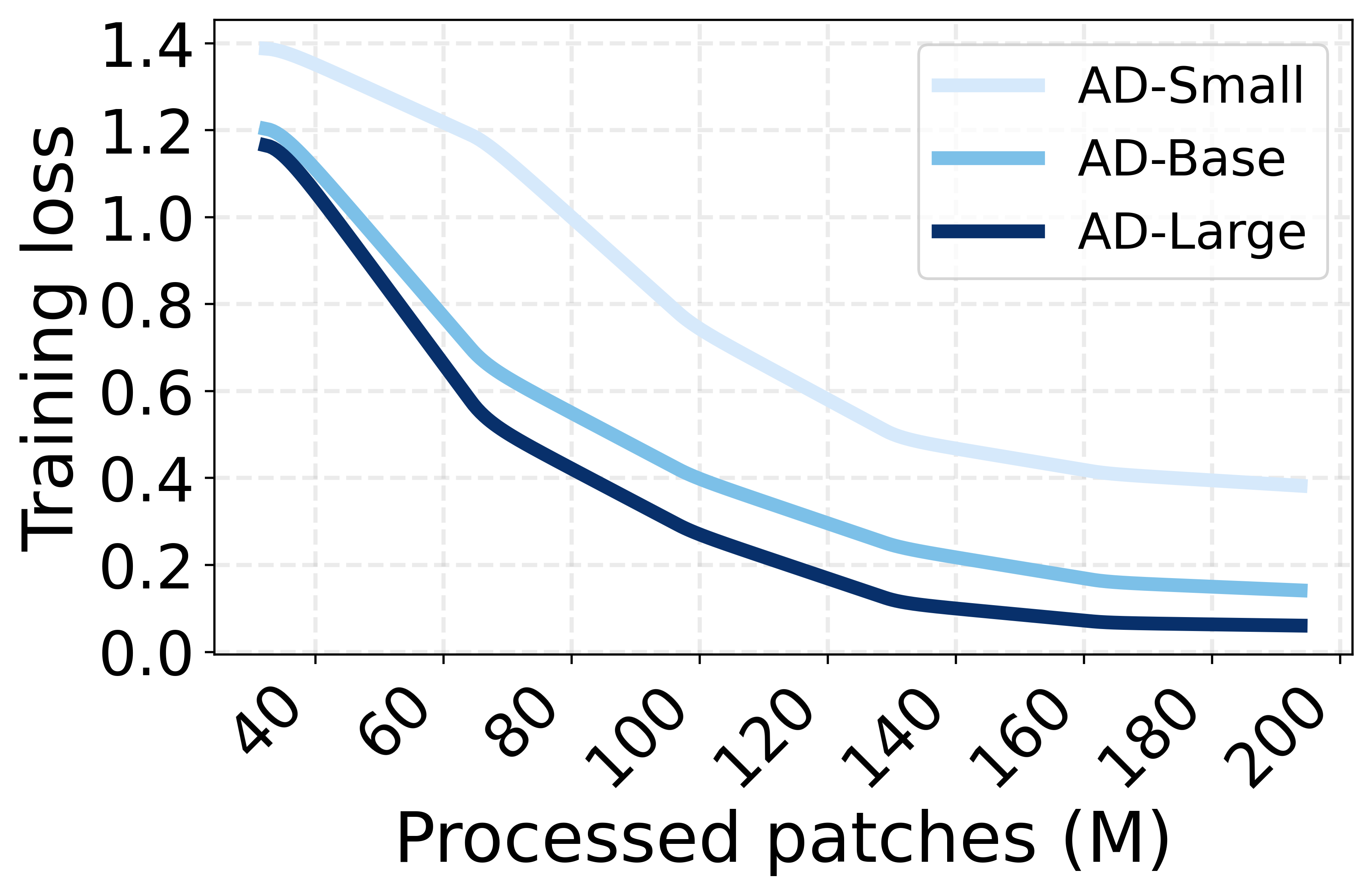}
    \vspace{-1.6em}
    \caption{Training loss.}
    \label{fig:loss}
\end{subfigure}
\hfill
\begin{subfigure}[t]{0.48\columnwidth}
    \centering
    \includegraphics[width=\linewidth]{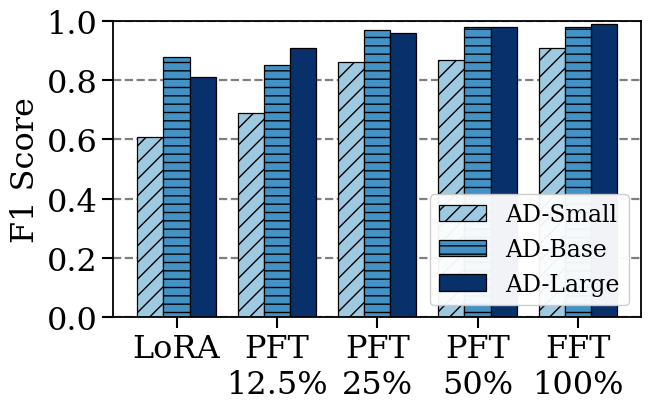}
    \vspace{-1.6em}
    \caption{F1-score.}
    \label{fig:sizes}
\end{subfigure}
\vspace{-0.3em}
\caption{Training loss and F1-score across different encoder sizes and fine-tuning strategies.}
\vspace{-1.5em}

\label{fig:training_summary}
\end{figure}

\noindent{\textbf{II) Fine-Tuning Efficiency.}}
Beyond raw detection accuracy, we also examine how the \textit{AD} block complexity and fine-tuning strategy jointly affect detection performance and training cost. As illustrated in Fig.~\ref{fig:training_summary}(b), F1-score is compared across various fine-tuning strategies, including Low-Rank Adaptation (LoRA) \cite{lora}, configured with a rank of 32 and a scaling factor of 64 applied to the query $W_Q$, key $W_K$, value $W_V$, and output projections of every attention layer, Partial Fine-Tuning (PFT) of the last 12.5\%, 25\%, and 50\% of \textit{Time-Series Encoder} layers, and Full Fine-Tuning (FFT). For \texttt{AD-Base} and \texttt{AD-Large}, F1-score already approaches that of FFT with 25\% of \textit{Time-Series Encoder} layers fine-tuned, and becomes nearly indistinguishable from FFT at 50\% PFT, indicating that only a fraction of the encoder needs to be updated to preserve detection performance at these scales. \texttt{AD-Small}, in contrast, benefits more from FFT, suggesting that smaller \textit{AD} block variants require broader parameter updates to adapt effectively. LoRA yields the weakest performance overall, across variants, particularly for \texttt{AD-Small}, reflecting its limited adaptation capacity relative to partial fine-tuning under a comparable parameter budget. These results indicate that \texttt{PRISMA} can be adapted at substantially reduced training cost by favoring PFT of mid-to-large encoder variants over FFT.

\noindent{\textbf{III) Generalization.}}
\label{sec:generalization}
We further evaluate the generalization capability of \texttt{PRISMA} on four unseen wireless environments excluded from both the pretraining corpus and the domain adaptation stage, spanning cellular \cite{anonymous_prisma_datasets}, Wi-Fi \cite{ad_1}, Bluetooth \cite{ble}, and LoRa \cite{lora_dataset} domains, each containing annotated anomalous events specific to its environment.

\begin{figure}[t]
\centering
\includegraphics[width=0.32\linewidth]{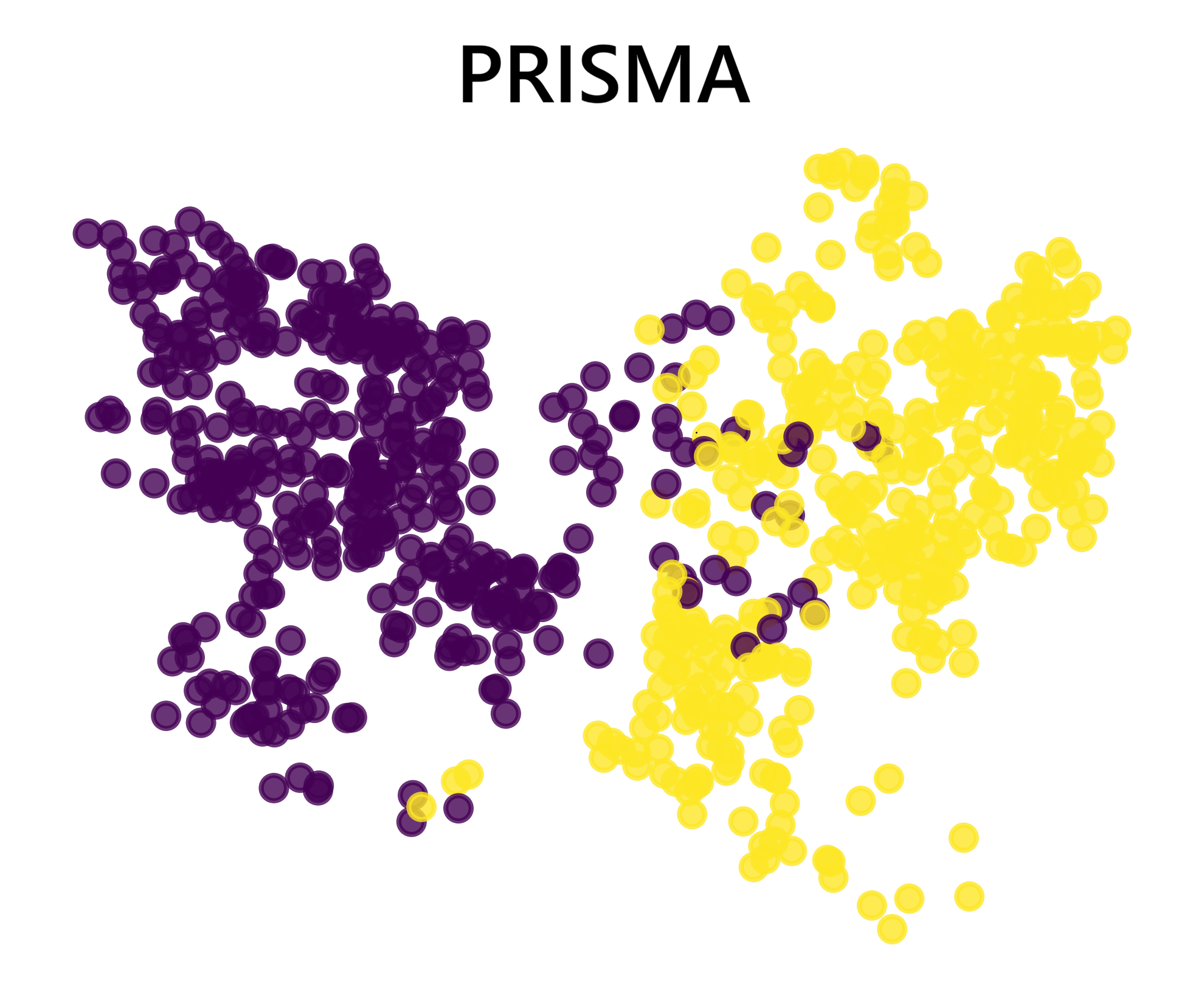}
\hfill
\includegraphics[width=0.32\linewidth]{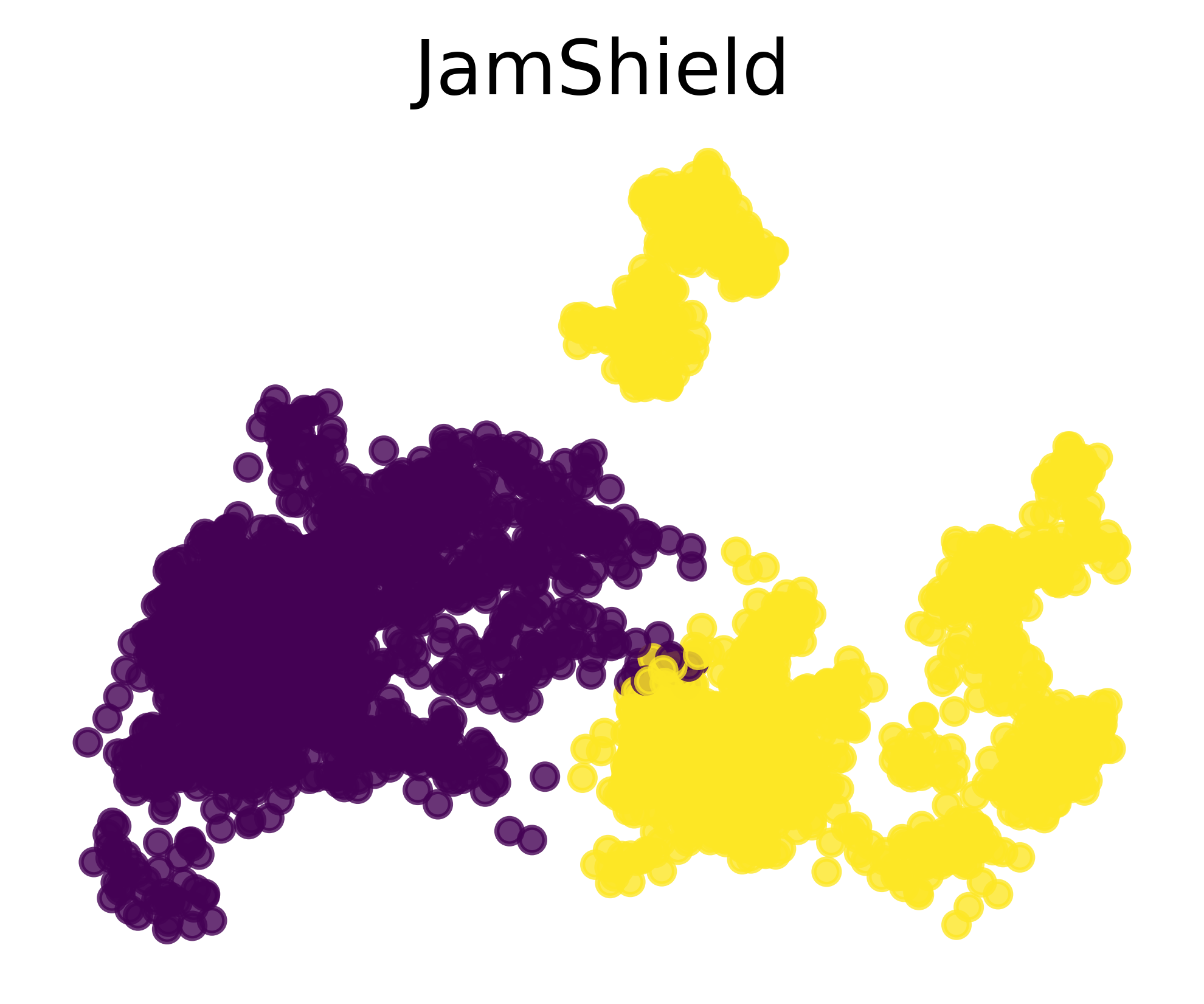}
\hfill
\includegraphics[width=0.32\linewidth]{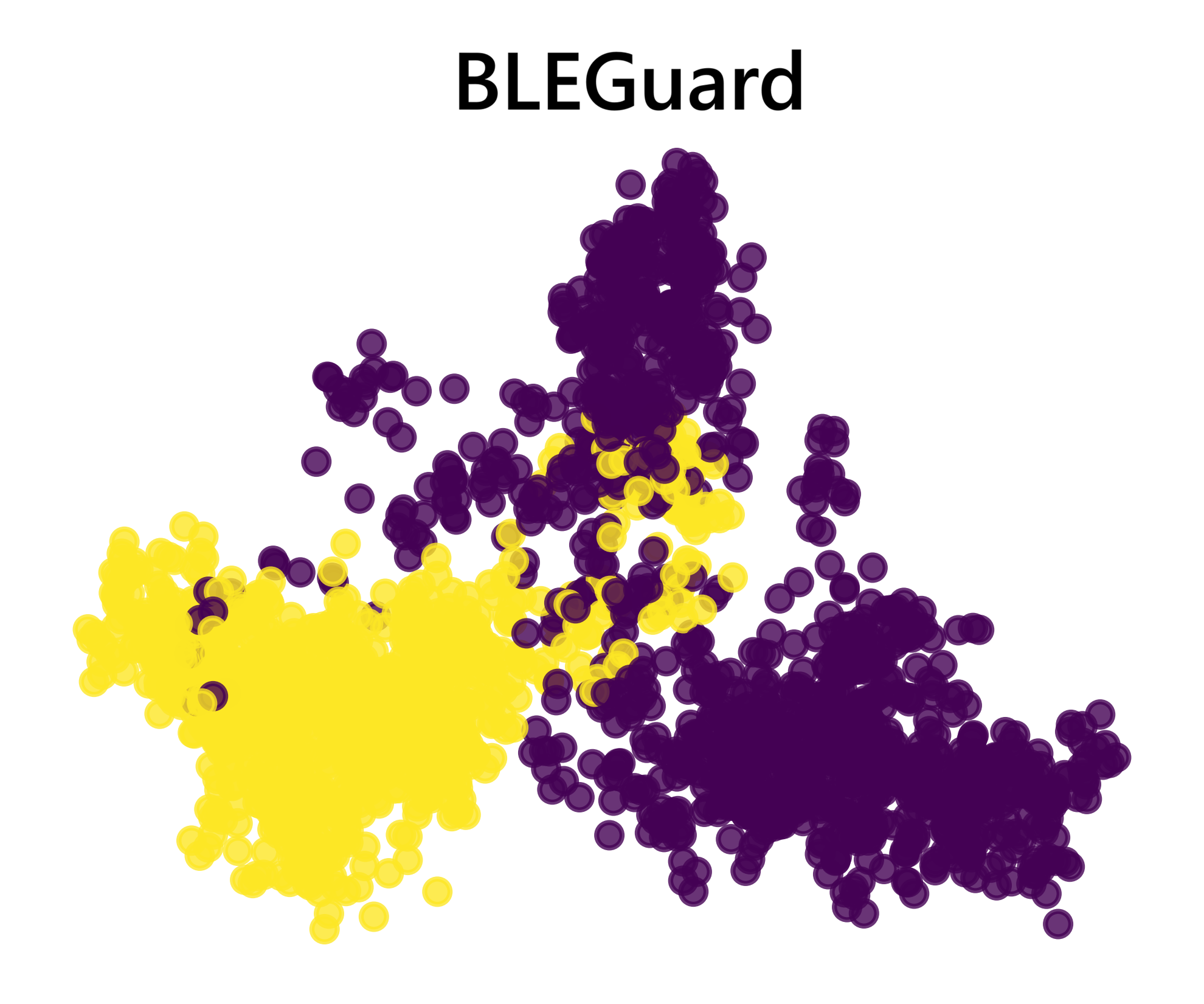}
\vspace{-0.5em}
\caption{\texttt{PRISMA} learns separable representations in a zero-shot setting across diverse wireless environments.}
\label{fig:representation_learning}
\vspace{-1em}
\end{figure}

First, we assess whether \texttt{PRISMA} learns representations that generalize in a zero-shot setting, without any dataset-specific fine-tuning. As illustrated in Fig.~\ref{fig:representation_learning}, which shows the window-level embeddings $z$ projected onto their first two principal components (PCA) \cite{pca}, the representations learned by the \textit{Time-Series Encoder} already form well-separated clusters between normal and anomalous behavior across these diverse environments, indicating that \texttt{PRISMA} captures generalizable temporal patterns rather than overfitting to a single deployment. Second, we quantify this transferability under a limited-supervision evaluation approach, in which the \textit{Time-Series Encoder} is frozen and only the \textit{Projection Head} is linearly probed for a single epoch on each target dataset. As summarized in Table~\ref{tab:f1_comparison}, \texttt{PRISMA} consistently achieves state-of-the-art detection performance under this setting, substantially outperforming both the general-purpose MOMENT encoder, which is not pretrained on RAN-specific telemetry, and \textit{SpotLight}, which, despite being purpose-built for RAN anomaly detection, generalizes considerably worse, as it is trained end-to-end for a single deployment and therefore lacks a transferable representation backbone. These results confirm that \texttt{PRISMA} learns robust, environment-agnostic representations that transfer reliably, without the cost of full retraining.

\begin{table}[t]
\centering
\setlength{\tabcolsep}{3.2pt}
\renewcommand{\arraystretch}{1.05}
\begin{tabular}{lccc}
\toprule
\textbf{Dataset} & \textbf{PRISMA} & \textbf{MOMENT} & \textbf{SpotLight} \\
 & F1 Score & F1 Score & F1 Score \\
\midrule
PRISMA (\texttt{cellular}) \cite{anonymous_prisma_datasets} & \textbf{0.94} & 0.83 & 0.81 \\
JamShield (\texttt{Wi-Fi}) \cite{ad_1} & \textbf{0.92} & 0.80 & 0.77 \\
BLEGuard (\texttt{Bluetooth}) \cite{ble} & \textbf{0.95} & 0.82 & 0.84 \\
LoRaWAN (\texttt{LoRa}) \cite{lora_dataset} & \textbf{0.92} & 0.72 & 0.69 \\
\bottomrule
\end{tabular}
\vspace{-0.5em}
\caption{F1-score comparison of \texttt{PRISMA} against baselines across diverse and unseen wireless environments.}
\label{tab:f1_comparison}
\vspace{-0.6em}
\end{table}

\begin{figure*}[t]
\centering

\renewcommand{\arraystretch}{1.25}
\setlength{\tabcolsep}{5pt}
\setlength\arrayrulewidth{0.8pt}
\arrayrulecolor{tableborder}

\newcommand{\bad}[1]{\textcolor{inacuratered}{\textbf{#1}}}
\newcommand{\good}[1]{\textcolor{accurateblue}{\textbf{#1}}}

\begin{tabularx}{\textwidth}{|X|X|>{\columncolor{prismablue}[0pt][\tabcolsep]}X|}
\hline
\begin{minipage}[t]{0.96\hsize}
\scriptsize
\setlength{\parskip}{0.5em}
\setlength{\parindent}{0pt}
RSRP decreased by 11.0 dB to a low of -98.0 dBm; overall RSRP ranged from -98.0 dBm to -87.0 dBm, with a mean of -91.0 dBm.
Uplink radio conditions degraded as well: UL SNR fell by 21.8 dB to a low of 1.4 dB, with UL SNR spanning 1.4 dB to 23.2 dB and averaging 14.5 dB.
UL MCS dropped by 8 to a low of 9; UL MCS ranged from 9.0 to 17.0 with a mean of 9.7. Downlink MCS remained flat at 7.0.
\end{minipage}
&
\begin{minipage}[t]{0.96\hsize}
\scriptsize
\setlength{\parskip}{0.5em}
\setlength{\parindent}{0pt}
Signal quality, as indicated by RSRP and UL SNR,
\bad{remained consistently stable}
throughout the observed period.
RSRP
\bad{held steady around -87 dBm},
showing
\bad{no noticeable drop}.
UL SNR likewise
\bad{stayed at a constant level},
indicating a stable uplink signal-to-noise ratio.
This suggested a consistent radio environment with minimal interference affecting signal reception.
There were
\bad{no significant drops}
in either RSRP or UL SNR, confirming a reliable radio link.
\end{minipage}
&
\begin{minipage}[t]{0.96\hsize}
\scriptsize
\setlength{\parskip}{0.5em}
\setlength{\parindent}{0pt}
\good{RSRP and UL SNR are identified as the two anomalous channels}, with the
\good{anomalous segment localized between timestep 64 and 128}.
Both are flagged
\good{because they degrade sharply over this interval and deviate well below their normal operating range}.
RSRP
\good{ranged from -98.0 dBm to -87.0 dBm with a mean of -91.0 dBm},
dropping from -87.0 dBm to a low of -98.0 dBm across the segment.
UL SNR
\good{spanned 1.38 dB to 23.2 dB with a mean of 14.5 dB},
falling to a low of 1.38 dB.
\end{minipage}
\\
\hline
\end{tabularx}

\begin{tabularx}{\textwidth}{XXX}
\centering\footnotesize\textbf{(a) Ground Truth (TelecomTS)}
&
\centering\footnotesize\textbf{(b) Vanilla LLM ($\text{RCA}_{\text{Raw}}$)}
&
\centering\footnotesize\textbf{(c) PRISMA}
\end{tabularx}

\vspace{-0.5em}

\caption{
Comparison of generated RCA reports across methods for a representative detected anomaly (jamming).
Inaccuracies in the \textit{Vanilla LLM} output are highlighted in
\textcolor{inacuratered}{\textbf{red}},
while accurate statements generated by \texttt{PRISMA} are highlighted in \textcolor{accurateblue}{\textbf{blue}}.
}
\label{fig:rca_comparison}
\vspace{-1.6em}
\end{figure*}

\begin{figure}[t]
\centering
\begin{subfigure}[t]{0.48\columnwidth}
    \centering
    \includegraphics[width=0.74\linewidth]{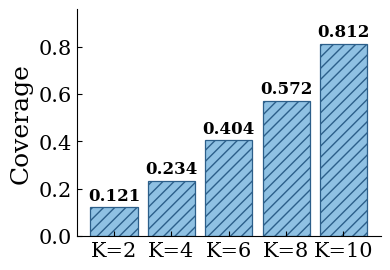}
    \vspace{-0.5em}
    \caption{Top-$K$ coverage.}
    \label{fig:acm_eval_a}
\end{subfigure}
\begin{subfigure}[t]{0.48\columnwidth}
    \centering
    \includegraphics[width=0.74\linewidth]{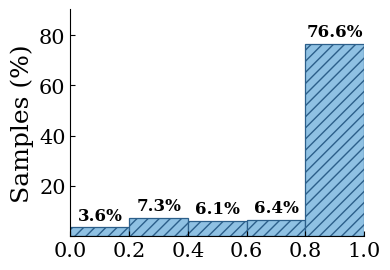}
    \vspace{-0.5em}
    \caption{Temporal precision.}
    \label{fig:acm_eval_b}
\end{subfigure}
\vspace{-0.2em}
\caption{\textit{Model Attribution} evaluated on TelecomTS annotations.}
\label{fig:acm_eval}
\vspace{-1.2em}
\end{figure}

\subsection{Root-Cause Analysis Performance}
\label{sec:root_cause_analysis}
\noindent To evaluate the root-cause analysis performance of \texttt{PRISMA}, we use the TelecomTS dataset, which provides ground-truth annotations for the underlying causes of anomalies.

\noindent{\textbf{I) Attribution Quality.}} We first assess whether the \textit{Model Attribution} module selects the correct evidence, comparing its output against the TelecomTS annotations. For KPI identification, we report top-$K$ coverage: the fraction of annotated anomalous KPIs recovered among the $K$ highest-ranked channels. For temporal localization, we report the temporal precision: the share of patches flagged as important that fall inside the annotated interval. The latter is computed per window and reported as a distribution, so that a value of $1.0$ indicates that every flagged patch lies within the true anomalous segment. As shown in Fig.~\ref{fig:acm_eval}, coverage grows monotonically with $K$, reaching $0.812$ at $K=10$ (our operating point). Temporal localization is concentrated at the upper end of this distribution, with $76.6\%$ of windows exceeding $0.8$, confirming that the evidence forwarded to the \textit{LLM Engine} is drawn almost entirely from the true anomalous interval.

\begin{table}[t]
\centering
\setlength{\tabcolsep}{4pt}
\renewcommand{\arraystretch}{1.05}
\begin{tabular}{lccc}
\toprule
\textbf{Backbone Family} & \textbf{RCAScore} & \textbf{Tie Rate} & \textbf{Win}$_{\text{PRISMA}}$ \\
\midrule
Gemma-3 \cite{gemma}      & 99.88\% & 22.4--29.4\% & 97.95\% \\
Ministral-3 \cite{liu2026ministral}  & 99.03\% & 11.1--32.4\% & 77.83\% \\
Qwen-3  \cite{qwen}      & 99.75\% & 13.5--27.6\% & 95.97\% \\
\midrule
\textbf{Overall} & \textbf{99.57\%} & \textbf{11.1--32.4\%} & \textbf{91.12\%} \\
\bottomrule
\end{tabular}
\vspace{-0.5em}
\caption{Aggregate RCA-Jury results by backbone family, averaged across backbone sizes.}
\label{tab:jury_summary}
\vspace{-2em}
\end{table}

\begin{figure}[t]
\centering
\begin{subfigure}[t]{0.48\columnwidth}
    \centering
    \includegraphics[width=0.84\linewidth]{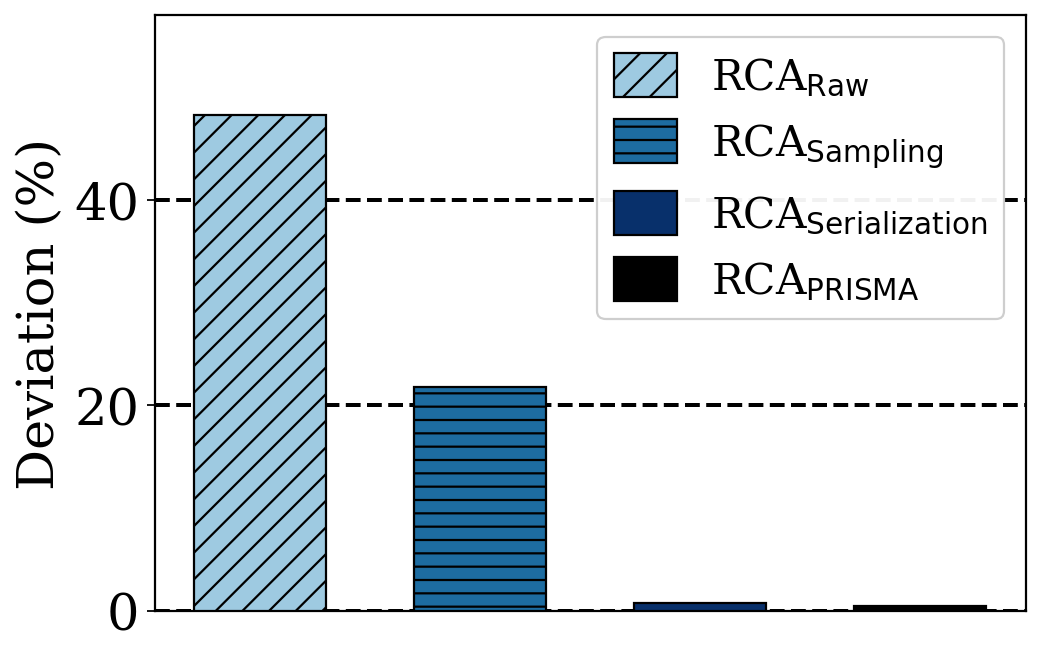}
    \vspace{-0.6em}
    \caption{Relative deviation.}
    \label{fig:relative_deviation}
\end{subfigure}
\begin{subfigure}[t]{0.48\columnwidth}
    \centering
    \includegraphics[width=0.84\linewidth]{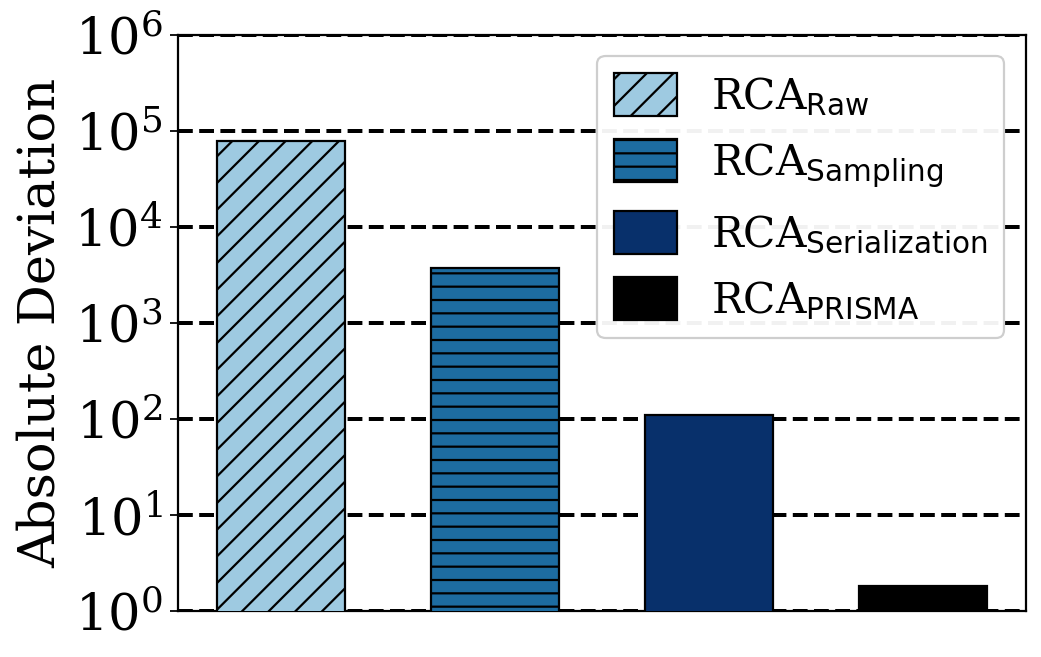}
    \vspace{-0.6em}
    \caption{Absolute deviation.}
    \label{fig:absolute_deviation}
\end{subfigure}
\vspace{-0.3em}
\caption{KPI numerical faithfulness.}
\label{fig:kpi_faithfulness_panel}
\vspace{-2em}
\end{figure}

\noindent{\textbf{II) Numerical Faithfulness.}} Building on the attributed evidence, Fig.~\ref{fig:kpi_faithfulness_panel} reports the numerical faithfulness of the generated RCA reports across all evaluated methods. The $\text{RCA}_{\text{Raw}}$ baseline exhibits the largest deviations, frequently producing verbose qualitative descriptions of KPI behavior without reporting concrete numerical values (see Fig.~\ref{fig:rca_comparison}). Such instances are excluded, and only responses containing explicit numerical values are retained for the deviation computation. Even under this restriction, the extracted values remain highly inaccurate, reflecting frequent numerical hallucinations. Incorporating sampling partially mitigates this issue: $\text{RCA}_{\text{Sampling}}$ reduces the relative deviation from 48.29\% to 21.82\%, although hallucinated values remain common, indicating that sampling alone is insufficient. Structured summarization brings the relative deviation close to its floor, as $\text{RCA}_{\text{Serialization}}$, which incorporates the \textit{Statistical Serializer}, falls below $1\%$. At this point the two remaining variants separate only in absolute terms, where $\text{RCA}_{\text{PRISMA}}$ reduces the residual error by approximately $60\times$, reflecting the combined effect of the \textit{Model Attribution} and \textit{Statistical Serializer} modules in providing the \textit{LLM Engine} with structured, attribution-aware context.

\begin{figure}[t]
\centering
\includegraphics[width=0.95\columnwidth]{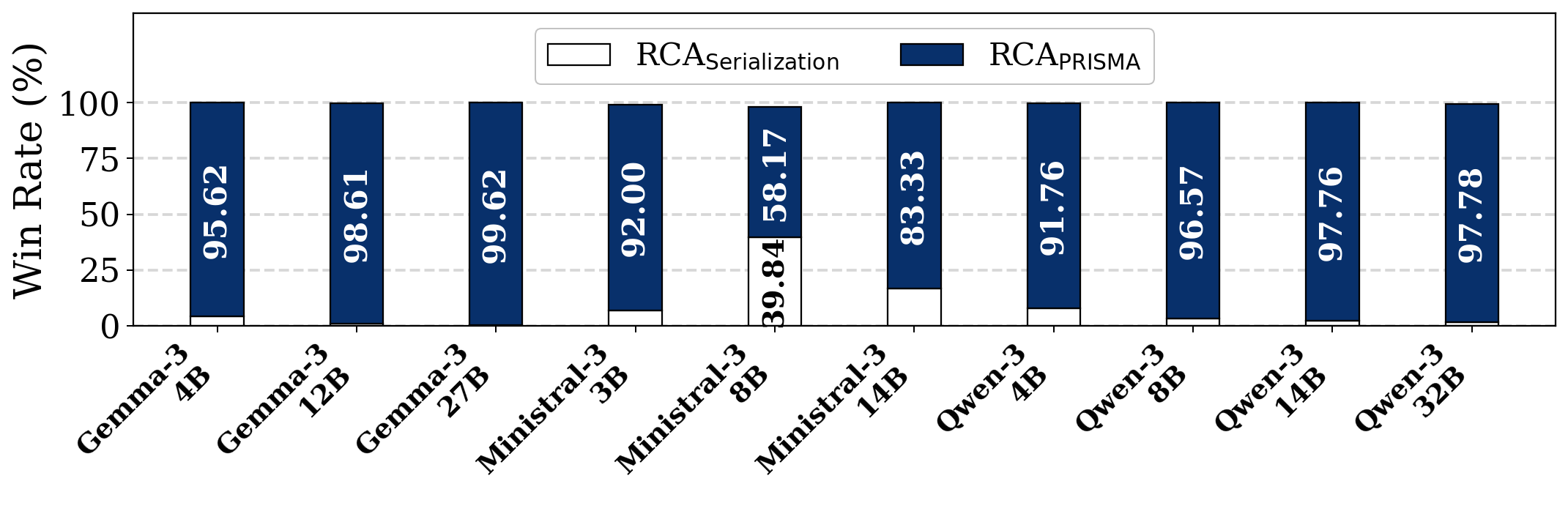}
\vspace{-1em}
\caption{RCA-Jury evaluation across different LLM models.}
\label{fig:rca_jury_panel}
\vspace{-1.1em}
\end{figure}

\noindent{\textbf{III) RCA-Jury Results.}} Finally, we assess the quality of the resulting reports. This comparison considers only $\text{RCA}_{\text{Serialization}}$ and $\text{RCA}_{\text{PRISMA}}$, given their superior performance relative to the $\text{RCA}_{\text{Raw}}$ and $\text{RCA}_{\text{Sampling}}$ baselines. As illustrated in Fig.~\ref{fig:rca_jury_panel}, judges systematically prefer $\text{RCA}_{\text{PRISMA}}$ across nearly all configurations, with preference rates among non-tied instances frequently exceeding 90\% for most Gemma-3 and Qwen-3 variants. In addition, Table~\ref{tab:jury_summary} shows that the \textit{RCAScore} averages 99.57\% and the \textit{Tie Rate} 20.55\%, confirming that \texttt{PRISMA} reliably produces factually grounded outputs. Overall, $\text{Win}_{\text{PRISMA}}$ averages 91.12\% versus 8.45\% for $\text{RCA}_{\text{Serialization}}$, demonstrating that the \textit{Model Attribution} module consistently enhances explanation quality across models regardless of backbone architecture.

\subsection{System Overhead}
\label{sec:sys_overhead}

\noindent Next, we evaluate the system-level overhead of \texttt{PRISMA} variants, focusing on the edge-deployed \textit{AD} block (the latency-critical component of the system) using a single NVIDIA RTX A6000 GPU. For each configuration, we repeat the inference process for 10 runs and report the average latency and resource utilization across various settings including: (i) input window length $T$, (ii) input dimensionality $C$, and (iii) the number of aggregated cell sites processed by the \textit{AD} block.

\begin{figure}[t]
\centering

\begin{subfigure}{\columnwidth}
\centering
\includegraphics[width=0.85\linewidth]{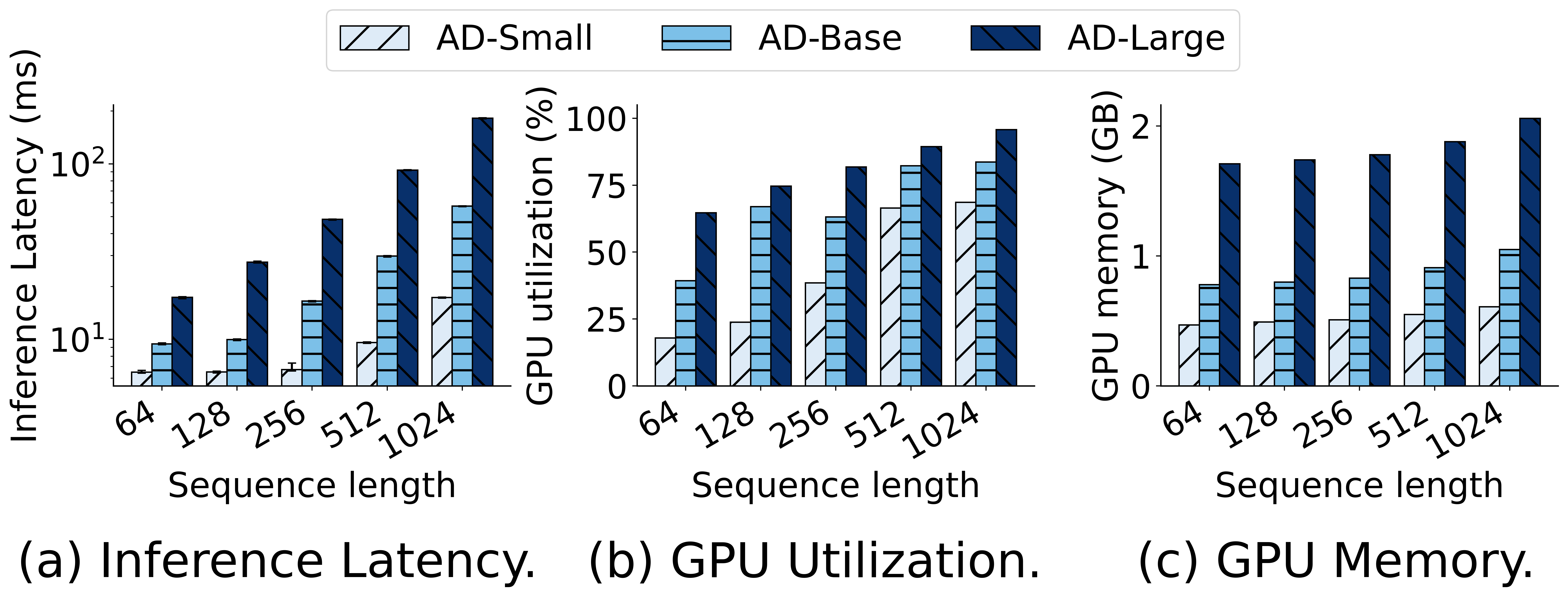}
\vspace{-0.5em}
\caption{Impact of input window length (inference).}
\end{subfigure}
\vspace{0.5em}
\begin{subfigure}{\columnwidth}
\centering
\includegraphics[width=0.85\linewidth]{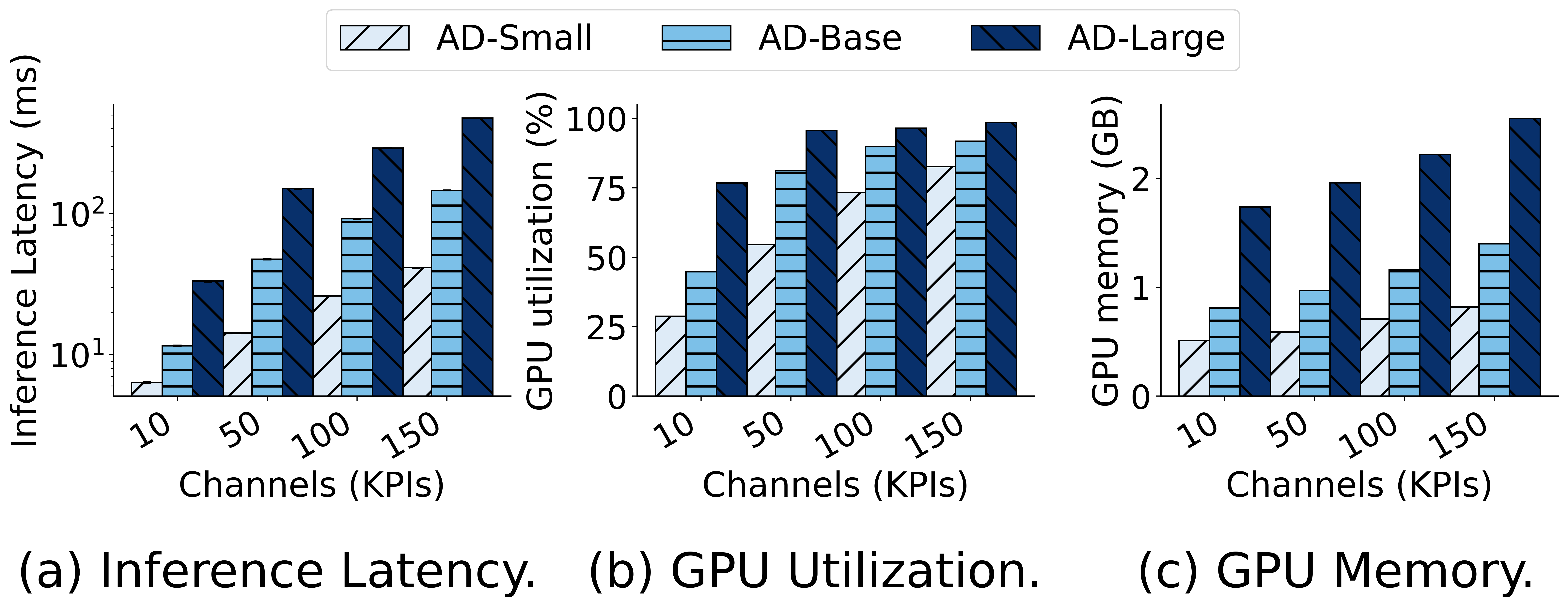}
\vspace{-0.5em}
\caption{Impact of channel dimensionality (inference).}
\end{subfigure}
\vspace{0.5em}
\begin{subfigure}{\columnwidth}
\centering
\includegraphics[width=0.85\linewidth]{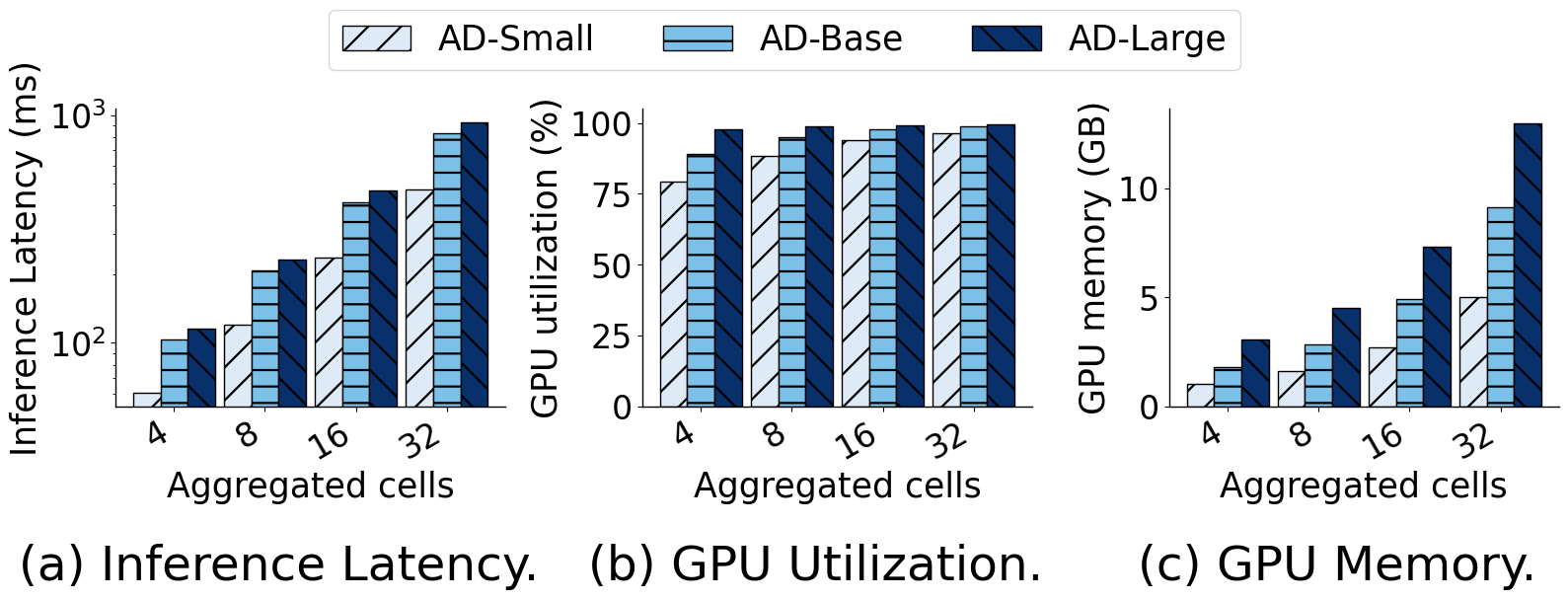}
\vspace{-0.5em}
\caption{Impact of aggregated cell sites (inference).}
\end{subfigure}
\vspace{-1.8em}
\caption{System-level performance of the \textit{AD} block.}
\label{fig:system_results}
\vspace{-1.5em}
\end{figure}

\noindent{\textbf{I) Impact of Input Window Length.}} Fig.~\ref{fig:system_results}(a) presents system performance as the input window length increases for $C=200$ channels. Although longer windows yield proportionally more patch embeddings, inference latency grows sublinearly and remains below 100\,ms: at these workloads the encoder is bound by memory transfer rather than computation, so additional patches are absorbed by unused parallelism. GPU utilization rises accordingly, while memory stays below 2\,GB. 

\noindent{\textbf{II) Impact of Input Channel Dimensionality.}} Fig.~\ref{fig:system_results}(b) shows how the number of input channels $C$ affects system performance, with the window length fixed at 512. Because patches are encoded independently per channel, increasing $C$ widens the batch rather than lengthening the attention sequence, leaving the quadratic cost of self-attention unaffected: latency stays below 150\,ms and memory slightly below 2\,GB even at the highest dimensionality. \texttt{PRISMA} therefore accommodates the wide telemetry vectors of production deployments without a proportional increase in cost.

\noindent{\textbf{III) Impact of Aggregated Cell Sites.}} Fig.~\ref{fig:system_results}(c) depicts system performance as the number of cells processed by the \textit{AD} block increases, with each contributing aggregated telemetry (200 channels) under a fixed window length of 512. Here the larger volume of patches drives up inference latency and GPU utilization more markedly than in the preceding settings, although latency remains below 1\,s across all three variants and GPU memory stays under 14\,GB at 32 aggregated cells. Since cells are processed independently, larger deployments can be further scaled horizontally across xApp instances, while remaining within the near-real-time latency constraints.

\subsection{Network Efficiency}
\label{sec:net_overhead}

\begin{figure}[t]
\centering
\includegraphics[width=0.9\linewidth]{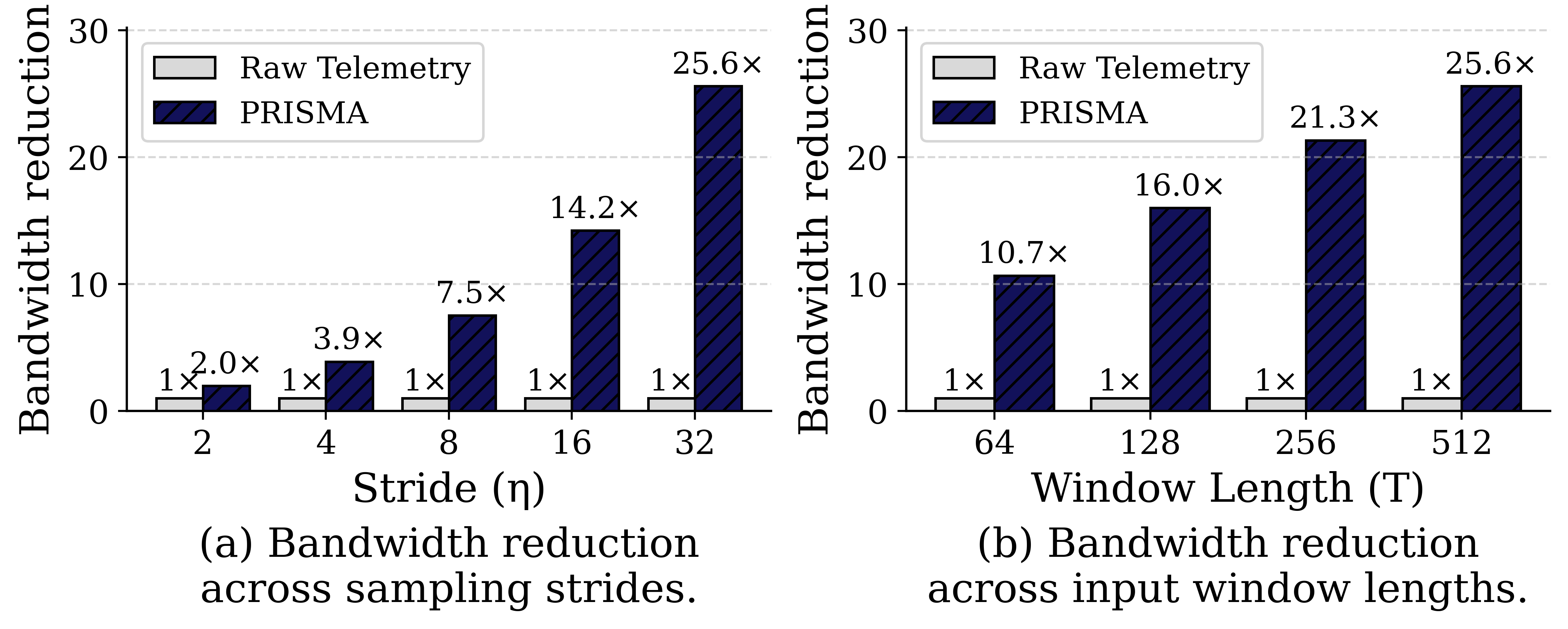}
\vspace{-0.4em}
\caption{Network efficiency gains of \texttt{PRISMA}.}
\label{fig:network_efficiency}
\vspace{-1.5em}
\end{figure}

\noindent Beyond computational overhead, we evaluate the network efficiency of \texttt{PRISMA}, measured as the relative bandwidth reduction over transmitting  raw telemetry to the \textit{LLM Engine}.

\noindent{\textbf{I) Impact of Sampling Stride.}}
Fig.~\ref{fig:network_efficiency}(a) evaluates bandwidth reduction as the sampling stride $\eta$ increases while using a fixed input window of $T=512$ measurements and $C=100$ channels. As the stride grows, fewer telemetry samples are transmitted, leading to progressively larger bandwidth savings. The reduction increases from $2.0\times$ at stride $\eta{=}2$ to $25.6\times$ at $\eta{=}32$, demonstrating that structured sampling can substantially reduce communication overhead while preserving sufficient contextual information for accurate RCA.

\noindent{\textbf{II) Impact of Input Window Length.}}
Fig.~\ref{fig:network_efficiency}(b) examines the effect of increasing the input window length $T$. Under a fixed sampling stride of $\eta{=}32$ and  $C=100$ input channels, the relative bandwidth savings remain consistently high, ranging from $10.7\times$ at $T{=}64$ to $25.6\times$ at $T{=}512$. This indicates that \texttt{PRISMA} scales effectively with larger telemetry windows, enabling substantial reductions in communication overhead even when processing longer observation horizons.

\begin{table}[t]
\centering
\scriptsize
\renewcommand{\arraystretch}{1.05}
\begin{tabular*}{\linewidth}{@{\extracolsep{\fill}} p{0.64\linewidth} >{\raggedleft\arraybackslash}p{0.28\linewidth} @{}}
\toprule
\textbf{Stage} & \textbf{Latency} \\
\midrule
1) Uplink transmission and reception at RIC & 121 $\pm$ 7.2 ms \\
2) Processing in the Near-RT RIC  & 0.4 $\pm$ 0.1 ms \\
3) Anomaly Detection (AD) block & 15.1 $\pm$ 0.6 ms \\
\midrule
(A) \textit{Total latency in the Near-real-time RIC (\textbf{AD xApp})} & \textbf{\textit{136.5 $\pm$ 7.2 ms}} \\
\midrule
1) Processing in the Non-RT RIC  & 0.3 $\pm$ 0.1 ms \\
2) Root Cause Analysis (RCA) block & 1570.7 $\pm$ 127 ms \\
\midrule
(B) \textit{Total latency in the Non-real-time RIC (\textbf{RCA rApp})} & \textbf{\textit{1571.0 $\pm$ 127.0 ms}} \\
\bottomrule
\end{tabular*}
\vspace{-0.6em}
\caption{Average latency breakdown of \texttt{PRISMA}.}
\label{tab:ota_latency}
\vspace{-1.9em}
\end{table}

\section{Evaluation under Real-world Anomalies}
\label{sec:real_evaluation}

\noindent Finally, we evaluate \texttt{PRISMA} under two real-world anomaly scenarios generated in our testbed. Both scenarios are implemented in a single-cell deployment operating in the n7 FDD band, serving a single attached UE that continuously generates uplink UDP traffic at a rate of 1\,Mbps. More specifically, we consider the following anomaly scenarios that were executed independently in non-overlapping time intervals:

\noindent \textbf{I) RF Interference.}
RF interference is introduced in the same uplink band used by the UE through an SDR jammer positioned approximately 0.5\,m from both the base station and the UE. The jammer dynamically varies its transmit gain from 0\,dB to 50\,dB (maximum transmit power of 16\,dBm).

\noindent \textbf{II) Computational Resource Contention.}
Computational anomalies are injected within the RAN stack by inducing controlled CPU resource contention using the \textit{stress-ng} tool on the threads responsible for the PHY and MAC layers.

For both scenarios, \texttt{PRISMA} continuously processes online telemetry data reported at 100\,ms intervals using sliding windows of 128 samples, corresponding to a temporal horizon of 12.8\,s. Each window consists of 14 KPIs collected from the PHY and MAC layers of the RAN (datasets publicly available at \cite{anonymous_prisma_datasets}). Subsequently, the incoming telemetry is processed according to the workflow described in Section~\ref{prisma_architecture}, enabling automated anomaly detection and diagnostic analysis. As a result, across both scenarios, \texttt{PRISMA} consistently detects anomalous behavior with an F1-score approaching 94\% on average, while the generated explanations localize the affected KPIs and time segments
consistent with the injected anomaly. Finally, Table~\ref{tab:ota_latency} summarizes the average latency of each processing stage within \texttt{PRISMA}.

\section{Conclusion}

\noindent In this work, we introduced \texttt{PRISMA}, a unified framework for joint anomaly detection and explainable root-cause analysis in Open RAN. Evaluation on publicly available datasets and a real testbed demonstrates that \texttt{PRISMA} achieves state-of-the-art detection performance, strong generalization, low-latency operation, and lightweight resource overhead, while producing accurate and reliable root-cause reports. Future work will extend \texttt{PRISMA} to large-scale, multi-cell deployments beyond our proof-of-concept testbed, evaluate it against a broader range of production faults, and complement its symptom-level attribution with causal analysis.


\newpage
\renewcommand{\refname}{References}
\bibliographystyle{IEEEtran}
\bibliography{main}

\end{document}